\documentclass[reprint,amsmath,amssymb,aps]{revtex4-2}
\usepackage{booktabs}
\usepackage{xcolor}
\usepackage{graphicx}
\usepackage{bm}
\usepackage{float}
\usepackage{amsmath}

\begin{document}

\newcommand{\nn}{\nonumber\\}
\newcommand{\beq}{\begin{equation}}
\newcommand{\eeq}{\end{equation}}
\newcommand{\bea}{\begin{eqnarray}}
\newcommand{\eea}{\end{eqnarray}}

\title{Mode entanglement and correlations in proton--neutron systems with isovector pairing interaction}

\author{P. Salamon}
\email{salamon.peter@atomki.hu}
\affiliation{HUN-REN Institute for Nuclear Research, Bem tér 18/c, Debrecen H-4026, Hungary}
\author{A. T. Kruppa}
\affiliation{HUN-REN Institute for Nuclear Research, Bem tér 18/c, Debrecen H-4026, Hungary}
\author{{\"O}. Legeza}
\affiliation{HUN-REN Wigner Research Centre for Physics, Konkoly-Thege Miklós út 29-33, Budapest H-1121, Hungary}
\author{J. Kovács}
\affiliation{HUN-REN Institute for Nuclear Research, Bem tér 18/c, Debrecen H-4026, Hungary}
\date{\today}

\begin{abstract}
For ground states of nuclear systems with isovector pairing interaction, mode entanglement and correlations are studied 
using the quantities one-mode entropy, one-body entanglement entropy, mutual information,
two-mode occupation number correlation and four-mode occupation number correlation.
In the analytically solvable case of dynamically broken SO(5) symmetry,
for a multiplicity-free single particle model space, 
it is shown that for self-conjugate nuclei 
one-body entanglement entropy and total correlation coincide and take the maximal value,
due to the equality of one-mode entropies.
Beyond these cases,  
full configuration interaction calculations are presented for the $sd$ shell taking into account 
nondegenerate single particle energies.
In the mutual informations for self-conjugate nuclei, a characteristic correlation pattern 
and an odd-even staggering effect are observed.
For seniority-zero states, some aspects of four-mode correlations are studied through two-mode correlations.  
\end{abstract}

\maketitle

\section{\label{sec1}Introduction}

Recently, from the perspective of entanglement 
 \cite{Amico2008,Horodecki2009,Benatti2020,Szalay2021,Szalay2015b}, a number of different nuclear systems 
have been investigated.
Without claiming to be exhaustive, we can mention that such studies are performed in the framework of 
no-core shell models \cite{Robin2021,Sarma2026,2611.15064}, 
shell models 
\cite{Legeza2015,Johnson2023,Tichai2024,Robin2604.26376,Xu2026,Tichai2023,Shinde2026,2611.08776,Kruppa2022,PerezObiol2023a,Brökemeier2025,Liang2025,
Shinde2025,Shinde2025b,Shinde2026c}, collective models \cite{Wang2025,Wang2026}, 
algebraic models
 \cite{Jafarizadeh2023,Ghapanvari2025,Ghapanvari2026}, 
particle-rotor models \cite{Chen2024,Chen2025,Dai2025,Wan2026}
and cluster models \cite{Xu2026b}.
Beyond low-lying states of nuclei, resonances \cite{Sehovic2026}, 
nuclear matter \cite{Gu2023} 
and scattering processes \cite{Bai2024,Li2024,Robin2025} are also studied from this perspective.

The characterization of entanglement in a many-body system may be interesting in various respects. 
For example, information about entanglement structure may give ideas to improve many-body techniques 
\cite{Legeza2003,Legeza2015,
Johnson2023,Gorton2024,Tichai2024,Robin2604.26376,Sehovic2026}, 
help to identify nuclear shell structure 
\cite{Tichai2023,Xu2026,Shinde2026,Robin2604.26376,2611.08776} 
and contribute to a better understanding of phase transitions 
\cite{Jafarizadeh2023,Ghapanvari2025,Ghapanvari2026}.

Since in general the connection between the Hamiltonian and the details of entanglement patterns
seems to be sophisticated, easily treatable simple models have also been examined intensively, 
so there are entanglement calculations for two-nucleon systems 
\cite{Kwasniewitcz2017,Kruppa2021,
Kovacs2025,Singh2506.16621,Pillai2026,Tateishi2609.12982},
the seniority model  \cite{Kruppa2022}, pairing systems \cite{Tullio2018,Cianciulli2024}, 
binary tree states \cite{Lacroix2024},  
Lipkin models \cite{Tullio2019,Faba2021,Faba2022,Hengstenberg2023} 
and other simple models \cite{Wurst2025}.

In this work we wish to contribute to this research direction 
by the study of the isovector pairing interaction in proton--neutron systems. 
Models with this type of interaction seem to be ideal for such investigations.  
On the one hand, there is an algebraic model \cite{Szpikowski2007,Isacker2003} that describes such interaction 
and gives simple analytical solutions for ground states of self-conjugate nuclei \cite{Dobes1998,Pittel1999};  
on the other hand, isovector pairing plays a crucial role in nuclear structure research
\cite{Engel1996,Poves1998,Dean2003,Frauendorf2014,Sagawa2016,Qi2026} and it is extensively studied
\cite{Miora2019,Pan2020b,Baran2020,Ma2025,Sahoo2026,Dong2026}.

It may be worth emphasizing that in this work the applied isovector pairing Hamiltonian describes interaction
not only between like nucleons, but also between unlike nucleons, that is, between a proton and a neutron.
This is also reflected in the fact that the simplest algebraic model of isovector pairing is based on
the group SO(5), while the algebraic model of pairing between like nucleons is based on the group SU(2) 
\cite{Isacker2003}.
This means a significant difference compared with the seniority model of like nucleons, 
for which one-mode entropies and one-body entanglement entropies have already been investigated \cite{Kruppa2022}.

The study of entanglement is a very broad field 
since we can consider different subsystems and 
different measures of entanglement \cite{Amico2008,Horodecki2009,Benatti2020,Szalay2021,Szalay2015b}.
In the present study we adopt the mode-partitioning approach \cite{Benatti2020}, 
which offers physically accessible subsystems
even in the case of indistinguishable particles.
We remark here that, following the terminology commonly used in this field, 
we will refer to the single particle (SP) orbitals as modes.
Among the various measures of entanglement, in this work we restrict ourselves to entanglement measures calculated 
by the von Neumann entropies of one-mode density matrices \cite{Legeza2003,Tullio2018,Kruppa2021,Robin2021}.
From one-mode density matrices we can determine occupation numbers, one-mode entropies, 
total correlation and one-body entanglement entropy to characterize the role of the individual modes
and the complexity of the wave function.

Beyond these,  correlations between the occupations of modes are also useful tools to 
get insight into the structure of the nuclear states. 
For this reason, mutual informations (MIs) \cite{Szalay2015} and two-mode occupation number 
correlations are also calculated.

At this point, we should note that a proceedings paper \cite{Shinde2025b} is directly related to the topic under consideration. 
In \cite{Shinde2025b}, the MIs of the ground state of the $pf$-shell nucleus $^{48}$Ti were compared for the KB3 interaction
and its modification, which was obtained by subtracting the isovector pairing term from the KB3 interaction.
The results of \cite{Shinde2025b} suggest that 
the isovector interaction plays an important role in shaping the correlation pattern observed in the MIs.

From the viewpoint of the number of particles, concerning the isovector pairing, 
our present paper represents an extension of our previous work \cite{Kovacs2025}, 
where only two-nucleon systems were considered.
This generalization opens a new direction of our study, 
since we can observe the dependence of the entanglement on the number of particles.

As we will see, in the case of degenerate single particle energies (SPEs) 
and uniform coupling strength the algebraic model of isovector pairing
provides solutions that can be expressed in simple formulas
and we obtain an analytical formula for one-mode entropies.
In addition, in the case of degenerate SPEs,  we can identify simple correlation patterns 
for the ground states of the studied self-conjugate nuclei.
However, in order to get insight into more realistic cases,
it is worthwhile to extend the investigation to models that possess nondegenerate SPEs. 
Exact solutions also exist for these cases, 
but the energy eigenfunctions are not available in simple analytical forms
 \cite{Richardson1966,Links2002,Dukelsky2004,Dukelsky2006,Sambataro2020a} 
and correlation patterns become much more complex. 
In the present work
we choose the region of $sd$-shell nuclei 
for detailed study
and we apply the USD interaction \cite{Wildenthal1984,Brown1988} 
to get realistic values for the strength of the pairing and for the SPEs.

Although, with respect to occupation-number correlations, 
the present paper focuses on two-mode correlations, 
the question of quartet formation provides strong motivation to study four-mode correlations.
This question is studied very extensively \cite{Sambataro2015,Baran2020,Sambataro2020}, 
since several models rely on the concept of quartets,  such as the quartet condensation model \cite{Sandulescu2012a}, 
the quartet model \cite{Sambataro2013}, the
quartet BCS model \cite{Baran2020a} and the analytical disentangled condensate model \cite{Baran2019}.
In this respect, it is particularly advantageous that for seniority-zero states
we can determine some four-mode correlations knowing only the two-mode correlations.
We will also investigate these consequences, but it is worthwhile to emphasize that the quantities studied in the present paper
characterize correlations without angular momentum or isospin coupling, 
so they do not directly demonstrate quartets or Cooper pairs.
We mention that the occurrence of quartets has been studied not only in atomic nuclei 
but also in other many-particle systems, for example, in systems of spin-3/2 fermions \cite{Barcza2012}.

The structure of the paper is the following: in Section \ref{sec2} the applied model is presented,  
in Section \ref{sec3} the ground state solutions of the exactly solvable cases are reviewed, in
Section \ref{sec4} results for one-mode entropies and one-body entanglement entropy are shown,
and in Section \ref{sec5}  patterns of MIs and other consequences of two-mode correlations are discussed.
Finally, in Section \ref{sec6} the main conclusions are summarized.

\section{\label{sec2}Isovector pairing model}

The algebraic model  
\cite{Isacker2003}
 of isovector pairing between protons and neutrons 
was elaborated in the 1960s \cite{Szpikowski2007}
applying the SO(5) quasispin group \cite{Flowers1964a}.
In the simplest form of this model the interaction possesses special symmetries, 
since the operator of the interaction is
both orbital angular momentum scalar and spin angular momentum scalar.
Therefore, it is worthwhile to define the interaction in the $LS$ coupling scheme, 
where these symmetries are explicitly shown. 

In this scheme we apply the operators $a^\dagger_{n,l,l_z,s_z,t_z}$ 
creating a nucleon with principal quantum number $n$, orbital angular momentum $l$ and its projection $l_z$,
spin $s=\frac{1}{2}$ and its projection $s_z$, isospin  $t=\frac{1}{2}$ and its projection $t_z$.
In the present work we assume that for any $\{n,l\}$ pair occurring in the model space,  
orbitals with all possible orbital angular momentum, spin and isospin projections are contained in the model space. 

Then, the time-reversed operators ${\tilde a}_{n,l,l_z,s_z,t_z}$ are introduced as 
\beq 
{\tilde a}_{n,l,l_z,s_z,t_z}
\equiv(-1)^{l+l_z+\frac{1}{2}+s_z+\frac{1}{2}+t_z}a_{n, l,-l_z, -s_z, -t_z}.
\eeq
These operators are components of the triple (orbital angular momentum, spin and isospin) tensors 
$a^\dagger_{n,l}$ and ${\tilde a}_{n,l}$, respectively, 
where for brevity the $s=\frac{1}{2}$ value of spin and the $t=\frac{1}{2}$ value of isospin are not indicated explicitly.

Next,  the isovector pair creation operators are defined as 
\beq\label{ivecop}
P^\dagger_{T_z}\equiv \sum_{n,l} \sqrt{\frac{2l+1}{2}}\left[a^\dagger_{n,l}
\otimes {a}^\dagger_{n,l}\right]^{0,0,1}_{0,0,T_z},
\eeq
where the sum runs over the quantum numbers determined by the SP orbitals,
$\otimes$ denotes the coupling of triple tensors,  
upper indices denote the orbital angular momentum, spin and isospin  quantum numbers of the coupled tensor 
and lower indices denote the corresponding projections. They form the components of the rank 1 isospin tensor  $P^\dagger$.
Similarly, by the introduction of the operators
\beq
\tilde P_{T_z}\equiv  \sum_{n,l} \sqrt{\frac{2l+1}{2}}\left[\tilde a_{n,l}
\otimes \tilde a_{n,l}\right]^{0,0,1}_{0,0,T_z},
\eeq
the rank 1 isospin tensor  $\tilde P$ is defined.

Since both $P^\dagger$ and $\tilde P$ are angular momentum scalar, spin scalar and rank 1 isospin tensor, 
they can be coupled to a triple scalar
to define the studied isovector pairing interaction \cite{Isacker2003} as 
\beq\label{V}
V\equiv -\sqrt{3}G \left [P^\dagger \otimes \tilde P \right]^{0,0,0}_{0,0,0}=-G \sum_{T_z} P^\dagger_{T_z} P_{T_z},
\eeq
where $G$ is a positive parameter and $P_{T_z}$ is the adjoint of $P^\dagger_{T_z}$.
 
In order to generalize this model it is worthwhile
to change from the $LS$ coupling scheme to the $jj$ coupling scheme.
So by the Clebsch-Gordan coefficients $C^{J,M}_{j,j_z,j',j'_z}$ we introduce the operators
\beq 
c^\dagger_{n,l,j,j_z,t_z}\equiv \sum_{l_z,s_z}C^{j,j_z}_{l,l_z,\frac{1}{2},s_z}a^\dagger_{n,l,l_z,s_z,t_z}
\eeq
creating a nucleon with total angular momentum $j$, its projection $j_z$ and isospin projection $t_z$. 
The corresponding time-reversed operators are introduced as
\beq 
{\tilde c}_{n,l,j,j_z,t_z}\equiv (-1)^{j+j_z+\frac{1}{2}+t_z}c_{n,l,j,-j_z,-t_z}.
\eeq
These operators are components of the double (angular momentum and isospin) 
tensors $c^\dagger_{n,l,j}$ and $\tilde c_{n,l,j}$, respectively.

In order for the description of the shell structure to be more realistic,
in the Hamiltonians of pairing models the two-body interaction term is often supplemented by a one-body term 
generated by SPEs \cite{Richardson1966,Dukelsky2004,Frauendorf2014,Qi2026}.
In the present study we apply SPEs associated with SP orbitals with good angular momentum 
to build into the model some consequences of the spin-orbit coupling.  
So we investigate the Hamiltonian 
\beq\label{ham}
 H=\sum_{n,l,j} \epsilon_ {n,l,j} {\hat N}_{n,l,j}+V,
\eeq
where
\bea
\hat N_{n,l,j}\equiv\sum_{j_z,t_z}c^\dagger_{n,l,j,j_z,t_z}c_{n,l,j,j_z,t_z}
\eea
is the particle number operator for the subshells that are determined by the triplet $\{n,l,j\}$; 
furthermore, $\epsilon_{n,l,j}$ is the corresponding SPE.

Due to the one-body term it seems to be practical to rewrite the interaction in terms of the $jj$ coupling scheme. 
So we rewrite the components of $P^\dagger$ and $\tilde P$ as  \cite{Dobes1998}
\bea
P^\dagger_{T_z}&=&\frac{1}{2}\sum_{n,l,j}\sqrt{2j+1}\left[c^\dagger_{n,l,j}\otimes c^\dagger_{n,l,j}\right]^{0,1}_{0,T_z}, \nn
\tilde P_{T_z}&=&\frac{1}{2}\sum_{n,l,j}\sqrt{2j+1}\left[\tilde c_{n,l,j}\otimes \tilde {c}_{n,l,j}\right]^{0,1}_{0,T_z},
\eea
where $\otimes$ denotes the coupling of double tensors, 
upper indices denote the angular momentum and isospin quantum numbers of the coupled tensor 
and lower indices denote the corresponding projections.

In the special case when all SPE levels are degenerate, 
the eigenvalue problem for this Hamiltonian can be solved analytically using group theory \cite{Engel1997} 
as will be discussed in the next section.
However, in a more general case the presence of nondegenerate SPEs in the Hamiltonian
builds into the model some consequences of the shell structure 
at the expense of requiring more sophisticated methods for an analytical treatment
 \cite{Richardson1966,Links2002,Dukelsky2006,Sambataro2020a}.
 
In this study investigations of nondegenerate SPEs are carried out in $sd$-shell nuclei 
by the full configuration interaction method.
For nondegenerate SPEs the solutions for the wave functions depend on the values of the SPEs 
and on the strength of the pairing interaction, 
so the problem arises of choosing relatively realistic values for these parameters.
In order to obtain such values,  we apply the SPEs of the USD interaction 
\cite{Brown1988} and determine a pairing strength from the two-body matrix elements (TBMEs) of the USD interaction.

The TBMEs of the USD interaction depend on the mass number through the factor $\left( \frac{18}{A}\right)^{0.3}$. 
However, in the present work, to compare results for different nuclei in the pairing model, 
it seems to be practical to apply a constant pairing strength that does not depend on the mass number. 

To do this, the factor $\left( \frac{18}{A}\right)^{0.3}$ of the TBMEs is replaced by a constant mean value, 
and henceforth matrix elements obtained in this way are referred to as average USD TBMEs.
Since the energy of one-particle nuclei does not depend on the TBMEs,
the mean value is calculated for the mass number region  $18\le A\le 40$.
So the $\left( \frac{18}{A}\right)^{0.3}$ factor is replaced by the integral mean
\bea
\frac{1}{40-18}\int^{40}_{18}\left(\frac{18}{A}\right)^{0.3}{\rm d}A\approx 0.875. 
\eea
 
Next, an estimate for the pairing strength $G$ is calculated from the average USD TBMEs. 
One possible approach to the problem is to represent the TBMEs of different interactions
 by vectors and introduce a scalar product \cite{Dufour1996} for the vector space.
The part of the spherical and isospin scalar two-body interactions that couples two-nucleon states
with quantum numbers $J=0$ and $T=1$ can be represented by a $D\times D$ matrix, 
where $D$ is the dimension of the basis of the vector space 
spanned by antisymmetric two-nucleon states with quantum numbers $J=0$ and $T=1$. 
The applied form of the isovector pairing potential contains only one parameter, the factor $G$, 
so potentials of the isovector pairing with different pairing strength $G$ 
correspond to a one-dimensional subspace of the mentioned set of $D\times D$ matrices.
We get an estimate for $G$ if the matrix corresponding to the average USD TBMEs is projected into this one-dimensional space
 by the Frobenius inner product \cite{Herzog2025}.

In the $sd$ shell the two-nucleon states with quantum numbers $J=0$ and $T=1$ constitute a vector space with dimension 9,  
so for these quantum numbers the average USD TBMEs determine a $9 \times 9$ matrix. 
By the projection of this matrix we obtain the value $G\approx 0.929$ MeV for the coupling strength.
Shell model calculations often apply
an isovector pairing strength that is inversely proportional to the mass number.
In the case of the $sd$ shell, 
the $G \approx \frac{24}{A}\text{ MeV}$ empirical relation \cite{Chen1978} yields a mean value of 0.871 MeV  for $G$, 
which is very close to the previous value.

\section{\label{sec3} Ground states of the model with dynamically broken SO(5) symmetry}

In the cases when all SPEs are zero, the Hamiltonian coincides with $V$ and it possesses exact analytical solutions 
due to the dynamically broken SO(5) symmetry \cite{Szpikowski2007}. 
The group SO(5) is generated by the components of $P^\dagger$, the components of its adjoint $P$, 
the components of the isospin operator $\hat T$ and the total particle number operator $\hat N$  \cite{Dobes1998}.

By the generators of the group SO(5) the operator of the isovector pairing interaction 
can be rewritten into the form \cite{Szpikowski2007}
\bea\label{dinsym}
V=-\frac{G}{2}\left(\hat C_2-\hat T^2-\frac{1}{4}(2\Omega-\hat N)(2 \Omega-\hat N+6) \right), 
\eea
where $\hat C_2$ is the second order Casimir operator of the SO(5) group  and
\bea
\Omega=\underset{n,l}{\sum} \left(2l+1\right)
\eea
is the number of the available time-reversed pairs per nucleon species, 
that is, $\Omega$ is a quarter of the total number of SP modes.

By the scalar product
\bea
P^\dagger \cdot P^\dagger\equiv \frac{1}{\sqrt{3}}  \left[P^\dagger \otimes P^\dagger\right]^{0,0}_{0,0}
\eea
for an equal number of protons and neutrons,  
the exact solutions for the ground state \cite{Dobes1998,Pittel1999} can be given as
\bea\label{analyticform}
\sim \left(P^\dagger \cdot P^\dagger\right)^{\lfloor \frac{N_{\rm pair}}{2}\rfloor }\left(P^\dagger_0 \right)^T\vert 0\rangle
\eea
where $\sim$ denotes that the normalization factor and the phase factor are omitted,
$N_{\rm pair}$ is the number of pairs, which is half of the number of valence nucleons $N_{\rm valence}$, $\lfloor x\rfloor$ 
is the floor function, $T$ is the isospin quantum number of the ground state and
$\vert 0\rangle$ denotes the vacuum of the core.
Beyond the half-filled shell it is worthwhile to introduce 
the notation $\vert \Omega \rangle$ for the vacuum of the filled $sd$ shell 
and to express the states by $\tilde P$.    In Table \ref{tableanalitic} explicit formulas are given in the case of $sd$-shell nuclei. 

\begin{table}[H]
\caption{\label{tableanalitic} Explicit formulas for the ground states of self-conjugate $sd$-shell nuclei 
for isovector pairing with degenerate SPEs. 
The third column shows that the isospin of the ground state is determined by the parity of the number of valence protons.  
For the notations see the text.
}
\begin{ruledtabular}
\begin{tabular}{llll}
$N_{\rm valence}$ & $N_{\rm pair}$ & Isospin & Ground state \\ \hline
0 & 0  & 0 &$\vert 0\rangle$ \\
2 & 1  &1 &$ \sim P^\dagger_0 \vert 0\rangle$ \\
4 & 2  &0 &$\sim P^\dagger \cdot P^\dagger  \vert 0\rangle$ \\
6 & 3  & 1 &$\sim \left(P^\dagger \cdot P^\dagger \right)P^\dagger_0 \vert 0\rangle$ \\
8 & 4  &  0 &$\sim \left(P^\dagger \cdot P^\dagger \right)^2 \vert 0\rangle$ \\
10&5  & 1 &$\sim \left(P^\dagger \cdot P^\dagger \right)^2  P^\dagger_0 \vert 0\rangle$ \\
12&6  &0 &$\sim \left(P^\dagger \cdot P^\dagger \right)^3\vert 0\rangle$ \\
14&7  & 1 &$\sim \left(\tilde P \cdot \tilde P \right)^2 \tilde P_0 \vert \Omega\rangle$ \\
16&8  & 0 &$\sim \left(\tilde P \cdot \tilde P \right)^2 \vert \Omega\rangle$ \\
18&9  & 1 &$\sim \left(\tilde P \cdot \tilde P \right) \tilde P_0 \vert \Omega\rangle$ \\
20&10& 0 &$\sim \tilde P \cdot \tilde P   \vert \Omega\rangle$ \\
22&11&1 &$ \sim \tilde P_0 \vert \Omega\rangle$ \\
24&12& 0 & $\vert \Omega \rangle$ 
\end{tabular}
\end{ruledtabular}
\end{table}

For the detailed study, we introduce new operators.
We define the operators
\bea\label{pnepdef}
{\cal P}^{\rm PN}_{n,l,j,j_z}&\equiv& c^\dagger_{n,l,j,j_z,-\frac{1}{2}}c^\dagger_{n,l,j,-j_z,\frac{1}{2}} 
\eea
for both positive and negative values of $j_z$,
and we define the operators
\bea\label{ppepdef}
{\cal P}^{\rm PP}_{n,l,j,j_z}
&\equiv& c^\dagger_{n,l,j,j_z,-\frac{1}{2}}c^\dagger_{n,l,j,-j_z,-\frac{1}{2}}
\eea
and
\bea\label{nnepdef}
 {\cal P}^{\rm NN}_{n,l,j,j_z}
&\equiv& c^\dagger_{n,l,j,j_z,\frac{1}{2}}c^\dagger_{n,l,j,-j_z,\frac{1}{2}},
\eea
for negative values of $j_z$.
These operators create from the vacuum proton--neutron, proton--proton and neutron--neutron 
pairs, respectively. They will be referred to as elementary pair operators, 
and the mode pairs, which define such an operator, will be referred to as elementary mode pairs.
These pairs are not angular momentum coupled pairs, but they have zero angular momentum projection.
It is worth pointing out here that 
if we substituted $-j_z$ for $j_z$ on the right-hand side of Eqs. (\ref{ppepdef}) and (\ref{nnepdef}), 
then the expression would merely change sign. Thus,
in the cases of  proton--proton and neutron--neutron elementary mode pairs
extending the definition to positive values of $j_z$ would not yield any new independent operators. 

The earlier introduced isovector pair operators can be expressed by the above elementary pair operators as
\bea\label{Poperator}
P^\dagger_{-1}&=&\sum_{n,l,j} \sum_{j_z=-j}^{-\frac{1}{2}} (-1)^{j-j_z}{\cal P}^{\rm PP}_{n,l,j,j_z}, \nn
P^\dagger_{0}&=&\frac{1}{\sqrt{2}}\sum_{n,l,j} 
\sum_{j_z=-j}^{j}(-1)^{j-j_z}{\cal P}^{\rm PN}_{n,l,j,j_z}, \nn
P^\dagger_{1}&=&\sum_{n,l,j} \sum_{j_z=-j}^{-\frac{1}{2}} (-1)^{j-j_z}{\cal P}^{\rm NN}_{n,l,j,j_z}.
\eea

This implies that the analytical solutions can be expressed by elementary pair operators.
That is, formally we can write 
\bea\label{ciform}
\psi=\sum_{i}C_{i} \Phi^{\rm SD}_i,
\eea
where each  $\Phi^{\rm SD}_i$ Slater determinant 
can be expressed by a product of elementary pair operators:
\bea \label{prodform}
\Phi^{\rm SD}_i=\left(\prod_{s}{\cal P}^{{\rm X}(i,s)}_{n(i,s),l(i,s),j(i,s),j_z(i,s)}\right)  \vert 0\rangle,
\eea
where ${\rm X}$ denotes ${\rm PP},{\rm NN}$ or $\rm{PN}$.

At this point, it is worthwhile to mention that in the definitions of elementary pairs 
(see Eqs. (\ref{pnepdef}), (\ref{ppepdef}) and (\ref{nnepdef}) ) 
every SP orbital occurs in exactly one unlike  (that is,  PN) elementary pair and in exactly one like 
(that is,  PP or NN) elementary pair.
This means that every orbital can form an elementary pair with only two orbitals, 
that is, the orbital of $c^\dagger_{n,l,j,j_z,t_z}$ can form an elementary pair only 
with the orbital of $c^\dagger_{n,l,j,-j_z,-t_z}$ (PN case) and the orbital of $c^\dagger_{n,l,j,-j_z,t_z}$ (PP or NN case).

This implies that the Slater determinants that contain the orbital of $c^\dagger_{n,l,j,j_z,t_z}$, 
but contain neither the orbital of $c^\dagger_{n,l,j,-j_z,-t_z}$ nor the orbital of $c^\dagger_{n,l,j,-j_z,t_z}$, 
have no contribution to the discussed solutions.
So a great advantage of the concept of elementary pairs is that if the Slater determinants are expressed in terms of elementary pairs 
we obtain significant restrictions 
on those subspaces of the many-body model space that can contain the presented analytical solutions.

We next note that for $j_z<0$ the identity 
\bea\label{identity}
{\cal P}^{\rm PP}_{n,l,j,j_z}{\cal P}^{\rm NN}_{n,l,j,j_z}
={\cal P}^{\rm PN}_{n,l,j,j_z}{\cal P}^{\rm PN}_{n,l,j,-j_z} 
\eea
 generally allows a Slater determinant to be expressed as a product of elementary pairs in several different ways.
Therefore, in order to obtain a unique expression, we will henceforth adopt the convention 
that using the identity in Eq. (\ref{identity}) 
we rewrite the Slater determinants as products containing the maximum possible number of PN elementary pairs.

The introduction of elementary pairs sheds light on important relations between occupation numbers and their correlations.
For a more concise presentation,  we introduce the occupation numbers of elementary pairs.
Having obtained a uniquely defined product form of the Slater determinants,
 we can define the occupation number of elementary pairs as
\bea
n_{{\cal P}^{\rm X}_{n,l,j,j_z}}
\equiv \underset{i}{\sum\nolimits^{\prime}} |C_i|^2,
\eea
where the  $\sum'$ notation means that the sum is restricted to those coefficients 
$C_i$ for which the product representation of the Slater determinants given by Eq. (\ref{prodform}) 
contains the elementary pair operator ${\cal P}^{\rm X}_{n,l,j,j_z}$.
 
Here it is worth emphasizing that 
\bea
n_{{\cal P}^{\rm X}_{n,l,j,j_z}}\neq\langle \psi\vert{\cal P}^{\rm X}_{n,l,j,j_z} \vert \psi \rangle, 
\eea
since the definition of $n_{{\cal P}^{\rm X}_{n,l,j,j_z}}$ applies 
the convention of rewriting the ${\cal P}^{\rm PP}_{n,l,j,j_z}{\cal P}^{\rm NN}_{n,l,j,j_z}$ terms, 
while the right-hand side is independent of this convention.

Since each Slater determinant in the studied configuration form is a product of elementary pair operators
acting on the vacuum, and every orbital can form an elementary pair with only two orbitals,
we can conclude that the occupation number of an orbital is the sum of the occupation numbers of the two elementary pairs 
that contain the given orbital.
In other words, the occupation numbers of the orbitals can be expressed by the occupation numbers of elementary pairs, as
\bea\label{occnumberp}
n_{n,l,j,j_z,t_z}&=&n_{{\cal P}^{\rm PN}_{n,l,j,j_z}}+n_{{\cal P}^{\rm PP}_{n,l,j,-\vert j_z \vert}}, 
\eea
for protons and
\bea
n_{n,l,j,j_z,t_z}&=&n_{{\cal P}^{\rm PN}_{n,l,j,-j_z}}+n_{{\cal P}^{\rm NN}_{n,l,j,-\vert j_z \vert}}, 
\eea
for neutrons,
where $n_{n,l,j,j_z,t_z}$ is the expectation value of
 $c^\dagger_{n,l,j,j_z,t_z} c_{n,l,j,j_z,t_z}$.

Finally, it is worth keeping in mind that from the viewpoint of the given analytical form of the ground states, 
presented in Eq. (\ref{analyticform}),  the important condition 
is not the zero values of the SPEs, but rather the degeneracy of the SPEs. 
If all SPEs are degenerate, then their presence means only an additional constant term in the Hamiltonian,  
so only the energy eigenvalues are shifted by a constant and the analytical solutions for the wave functions remain unchanged.
 
\section{\label{sec4}One-mode entropies}
 
Since the notion of entanglement is defined for a given identification of subsystems, 
in general there are several partitionings to define subsystems  \cite{Horodecki2009,Szalay2015b}.
From the viewpoint of mode entanglement, one of the simplest ways to divide the system into two subsystems
 is to let one subsystem consist of a single mode and the other of all the remaining modes 
\cite{Legeza2003,Tullio2018,Kruppa2021,Robin2021,Gigena2015}.
In this case the entanglement of the wave function can be characterized by the one-mode entropy, that is, the
entropy of the one-mode reduced density matrix associated with the given mode \cite{Legeza2003,Tullio2018,Kruppa2021,Robin2021,Gigena2015,Tullio2018}.

By the introduction of the functions
\bea
{\rm H} (x)\equiv \Big \{ 
\begin{array}{cc}
-x \log_2 (x) &{\rm ~~for~~} x>0,  \\ 
0 &{\rm ~~for~~} x=0,
\end{array}
\eea
and 
\bea\label{smallh}
{\rm h} (x)\equiv {\rm H} (x)+{\rm H} (1-x),
\eea
for a given wave function $\psi$
the one-mode entropy \cite{Gigena2015} of the $i$-th mode can be defined  as
\bea\label{sidef}
S^{\rm 1M}_i\equiv {\rm h}(n_i),
\eea
where 
\bea
\hat n_i\equiv  c_i^\dagger c_i 
\eea
is the mode occupation number operator for the mode $i$ and $n_i=\langle\hat n_i\rangle$, 
where the notation 
$\langle \hat O \rangle\equiv\langle \psi |\hat O|\psi\rangle$
is introduced for the expectation value of an operator $\hat O$.

A more concise characterization of the wave function can be achieved by the introduction of the total correlation
\cite{Legeza2004,Stemmle2018} and the one-body entanglement entropy \cite{Gigena2015,Gigena2016}.
Total correlation is the sum of one-mode entropies for all modes,
\bea
I_{\rm tot}\equiv\sum_i S^{\rm 1M}_i,
\eea
while one-body entanglement entropy is the minimum of total correlation for the different SP bases. 
That is, the one-body entanglement entropy is
\beq
S^{\rm{1B}}\equiv{\rm min }~ I_{\rm tot},
\eeq
where the minimum is over all orthonormal bases of the SP Hilbert space.

\subsection{\label{subsec4.1} One-mode entropies in the model with degenerate SPEs}

Degenerate SPEs greatly simplify the investigations of the wave functions, 
since in this case ground state wave functions are independent of the parameter $G$.
For the $T_z=0$ cases the characterization of the one-mode entropies is particularly simple since, 
as can be proved,  the values of one-mode entropies are the same for any mode of the usual $jj$-coupled SP basis.

The situation is further simplified if the SP model space does not contain two different orbitals 
with the same $j$, $j_z$ and $t_z$ quantum numbers.
In this case the one-particle reduced density matrices of the $T_z=0$ ground states are proportional to the unit matrix, 
so any mode of any SP basis is a natural orbital.
This significant simplification leads to coincidence of the 
total correlation and the one-body entanglement entropy; 
furthermore, this common value is determined by the number of valence nucleons.
Moreover, if the modes belong to one major oscillator shell, the one-body entanglement entropy attains its maximum 
in the case when the mass number corresponds to the half-filled shell. 

When we work in the previously introduced $jj$-coupled SP basis, 
the modes are indexed by quantum numbers $n$, $l$, $j$, $j_z$ and $t_z$, 
and one-mode entropies and occupation numbers are denoted as $S^{\rm 1M}_{n,l,j,j_z,t_z}$ and $n_{n,l,j,j_z,t_z}$.
To prove that in this SP basis the values of one-mode entropies are the same for nuclei 
with an equal number of protons and neutrons,
first we consider some consequences of symmetries.
Since the ground state wave function has zero angular momentum, 
one-mode entropies are independent of the $j_z$ quantum number of the mode, 
as mentioned in \cite{Kovacs2025}. 
Furthermore, $T_z=0$ implies that one-mode entropies are independent of the $t_z$ quantum number of the mode, 
as is also shown in \cite{Kovacs2025}.
So the mentioned symmetries ensure that the values of one-mode entropies are the same for the modes characterized by a 
common triplet $\{n,l,j\}$.

In the next step of the proof, let us consider two different triplets and denote them by $\{n',l',j'\}$ and  $\{n'',l'',j''\}$.  
Applying the previous consequences of symmetries and the form of one-mode entropies given by Eq. (\ref{sidef}), 
it is sufficient to prove that 
\bea
n_{n',l',j',j'_z,t'_z}=n_{n'',l'',j'',j''_z,t''_z}
\eea
for a particular case of  $j'_z$, $t'_z$, $j''_z$ and $t''_z$.

If $j'=j''$, the expressions given in Eqs. (\ref{Poperator}) for pair creation operators $P^\dagger_{-1}$, $P^\dagger_{0}$ and
$P^\dagger_{1}$ are symmetric under the interchange of the triplets $\{n',l',j'\}$ and  $\{n'',l'',j''\}$.
Since the wave function can be expressed by operators  $P^\dagger_{-1}$, $P^\dagger_{0}$ and
$P^\dagger_{1}$ (see Eq. (\ref{analyticform})), the wave function is also symmetric under the interchange of the triplets.
This implies, for example, the equations 
\bea
n_{{\cal P}^{\rm PN}_{n',l',j',-\frac{1}{2}}}=n_{{\cal P}^{\rm PN}_{n'',l'',j'',-\frac{1}{2}}}
\eea
and 
\bea
n_{{\cal P}^{\rm PP}_{n',l',j',-\frac{1}{2}}}=n_{{\cal P}^{\rm PP}_{n'',l'',j'',-\frac{1}{2}}}, 
\eea
which, according to Eq.   (\ref{occnumberp}), imply
\bea
n_{n',l',j',-\frac{1}{2},-\frac{1}{2}}=n_{n'',l'',j'',-\frac{1}{2},-\frac{1}{2}}.
\eea

In the other cases, when  $j' \neq j''$, we can use the notation $j''$ for the larger quantum number,  so we can assume that
$j'<j''$. Then, $\frac{3}{2}\le j''$, so $j''_z$ can take at least two different values in the interval $[-j'',-\frac{1}{2}]$. 
So we can choose a value for  $j''_z$  for which the parities of $j'-\left(-\frac{1}{2}\right)$ and  $j''-j''_z$ are the same.
Let us denote this value by $\overline j_z$. 
In Eqs. (\ref{Poperator}) each term in the sums is labelled by four indices ($n$, $l$, $j$, and $j_z$).
These expressions for the pair creation operators $P^\dagger_{-1}$, $P^\dagger_{0}$ and
$P^\dagger_{1}$ are symmetric under the interchange  
$\{n',l',j',-\frac{1}{2}\}\leftrightarrow \{n'',l'',j'',\overline j_z\}$, 
so the wave function is also symmetric under the interchange of these 4-tuples.
This implies the equations 
\bea
n_{{\cal P}^{\rm PN}_{n',l',j',-\frac{1}{2}}}=n_{{\cal P}^{\rm PN}_{n'',l'',j'',\overline j_z}} 
\eea
and 
\bea 
n_{{\cal P}^{\rm PP}_{n',l',j',-\frac{1}{2}}}=n_{{\cal P}^{\rm PP}_{n'',l'',j'',\overline j_z}}, 
\eea
which imply 
\bea
n_{n',l',j',-\frac{1}{2},-\frac{1}{2}}=n_{n'',l'',j'',\overline j_z,-\frac{1}{2}},
\eea
 which completes the proof.

This means that for the discussed ground states and for the applied $jj$-coupled SP basis the occupation numbers 
are the same for every mode. 
Obviously, this same value of the occupation numbers is the ratio 
of the number of valence nucleons to the number of modes.

Next, we consider SP bases where every $j$ quantum number occurs in only one $\{n,l,j\}$ triplet. 
For brevity, henceforth we refer to these cases as multiplicity-free SP bases  \cite{Kruppa2022}.
This is the common situation when the SP model space is restricted to one major oscillator shell, 
and in this case a drastic simplification occurs with far-reaching consequences. 

For the states that have definite angular momentum projection quantum number and isospin projection quantum number, 
the expectation values
$\langle c^\dagger_{n',l',j',j'_z,t'_z} c_{n'',l'',j'',j''_z,t''_z}  \rangle$ are proportional to $\delta_{j'_z,j''_z}\delta_{t'_z,t''_z}$.
Furthermore, as mentioned in \cite{Kruppa2022}, for the states that possess zero angular momentum quantum number, 
$\langle c^\dagger_{n',l',j',j'_z,t'_z} c_{n'',l'',j'',j''_z,t''_z}  \rangle$ is proportional to $\delta_{j',j''}$. 
These symmetry consequences imply that for a multiplicity-free SP basis 
$\langle c^\dagger_{n',l',j',j'_z,t'_z} c_{n'',l'',j'',j''_z,t''_z}  \rangle$ is proportional to 
$\delta_{n',n''}\delta_{l',l''}\delta_{j',j''}\delta_{j'_z,j''_z}\delta_{t'_z,t''_z}$, 
that is, the one-particle reduced density matrix defined by the elements
\bea
\rho_{i,j}\equiv\langle c^\dagger_{j} c_{i}  \rangle
\eea 
is diagonal.

This means that for the $T_z=0$ ground states 
the one-particle reduced density matrix is proportional to the unit matrix, 
so any element of any orthonormal SP basis is an eigenvector of this matrix. 
In other words,  for these ground states any SP state is a natural orbital.
Since the one-body entanglement entropy can be calculated  \cite{Gigena2015} as
\beq\label{onebent}
S^{\rm{1B}}=\sum_{i=1}^{d} {\rm h} (\tilde n_i),
\eeq 
where $\tilde n_i$ denotes the occupation number of the $i$-th natural orbital,
we can see that one-body entanglement entropy and total correlation coincide.
With the previous notations the number of modes is $4\Omega$ and $N_{\rm valence}=2N_{\rm pair}$, 
so
\bea\label{s1b}
S^{\rm{1B}}=4\Omega\left({\rm h} \left(\frac{N_{\rm pair}}{2\Omega}\right)\right)
\eea
for these special cases. For self-conjugate nuclei $N_{\rm pair}$ coincides with the number of valence protons.

\begin{figure}
\includegraphics[width=7.5cm]{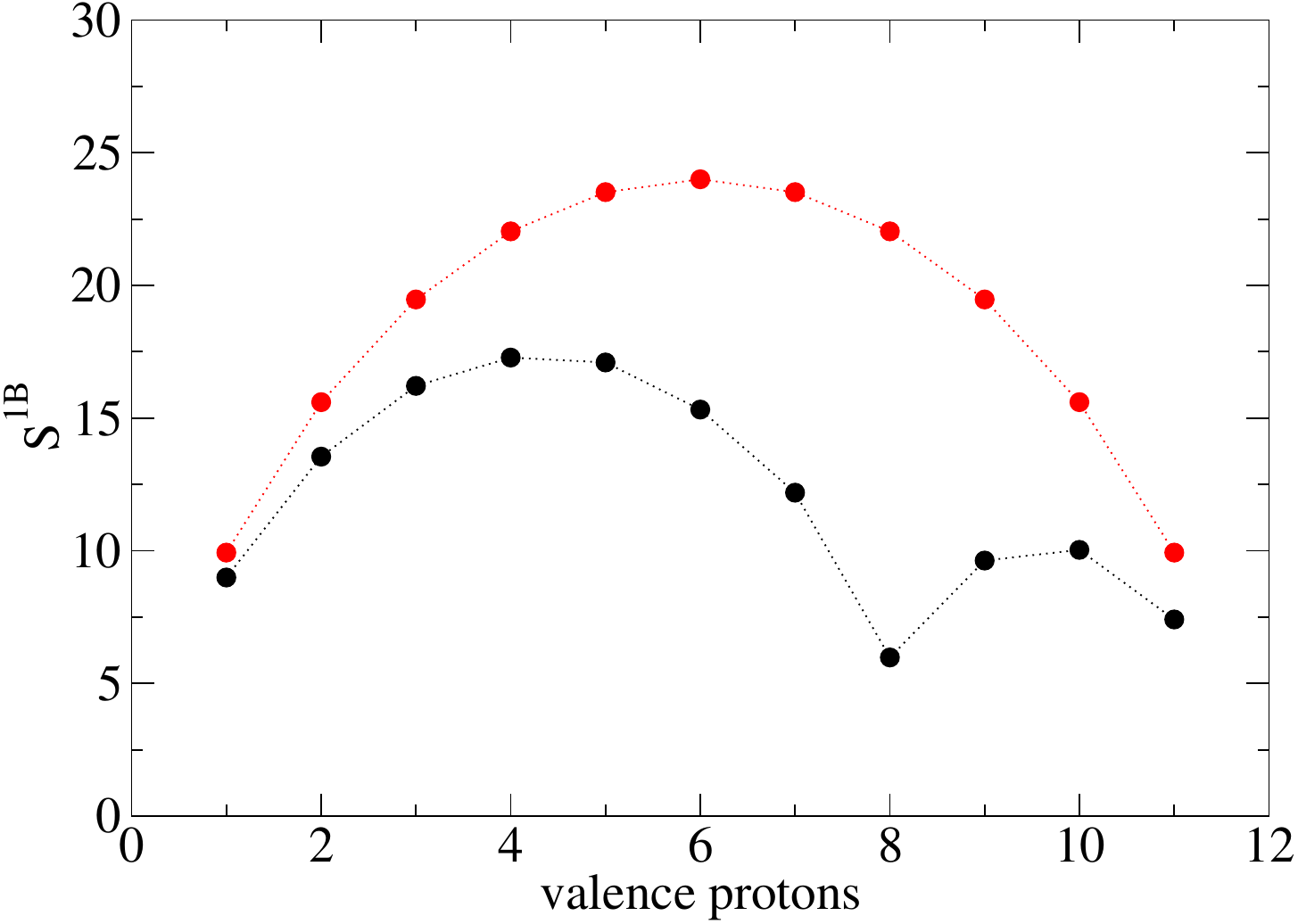}
\caption{\label{S1B} One-body entanglement entropy of the ground state of $N=Z$ nuclei as a function 
of the number of valence protons.  
Red points calculated with degenerate SPEs,
black points calculated with the SPEs of the USD interaction.}
\end{figure}

To visualize this analytical formula,  
for the case of degenerate SPEs Fig. \ref{S1B} displays with red points $S^{\rm{1B}}$ 
as a function of valence protons in the case of self-conjugate $sd$-shell nuclei.
It can be seen that for degenerate SPEs the one-body entanglement entropy has a maximum
at the half-filled shell, that is, at $N_{\rm valence}=2 \Omega=12$, and it has minima
when we approach the empty shell or the completely filled shell.
The qualitative behavior of this function can be interpreted as meaning that the one-body entanglement entropy 
in some sense measures the complexity of the wave function, 
and the number of Slater determinants in the algebraic forms of Table \ref{tableanalitic} suggests 
that the most complex wave function belongs to the half-filled shell. 
Finally, it is worth noting that, for a particle number of $2\Omega$ and a mode number of  $4\Omega$, 
the value given by Eq. (\ref{s1b}) is the maximum possible value of the one-body entanglement entropy, 
owing to the equality of the one-mode entropies.

\subsection{\label{subsec4.2}One-mode entropies in the model with nondegenerate SPEs}

In the presence of nondegenerate SPEs, we cannot apply the method based on dynamically broken symmetry.
The problem remains exactly solvable even in this case by other methods \cite{Dukelsky2006}, 
but the obtained analytical formulas of the wave functions are not simple  \cite{Sambataro2020a}.
Therefore, for the case of nondegenerate SPEs, 
full configuration interaction calculations were performed with the BIGSTICK program \cite{Johnson2013,Johnson2025}.
For the calculation of entanglement and correlation measures we applied our own codes 
and the program DMRG-Budapest \cite{Legeza2022}.

\begin{figure}
\includegraphics[width=7.5cm]{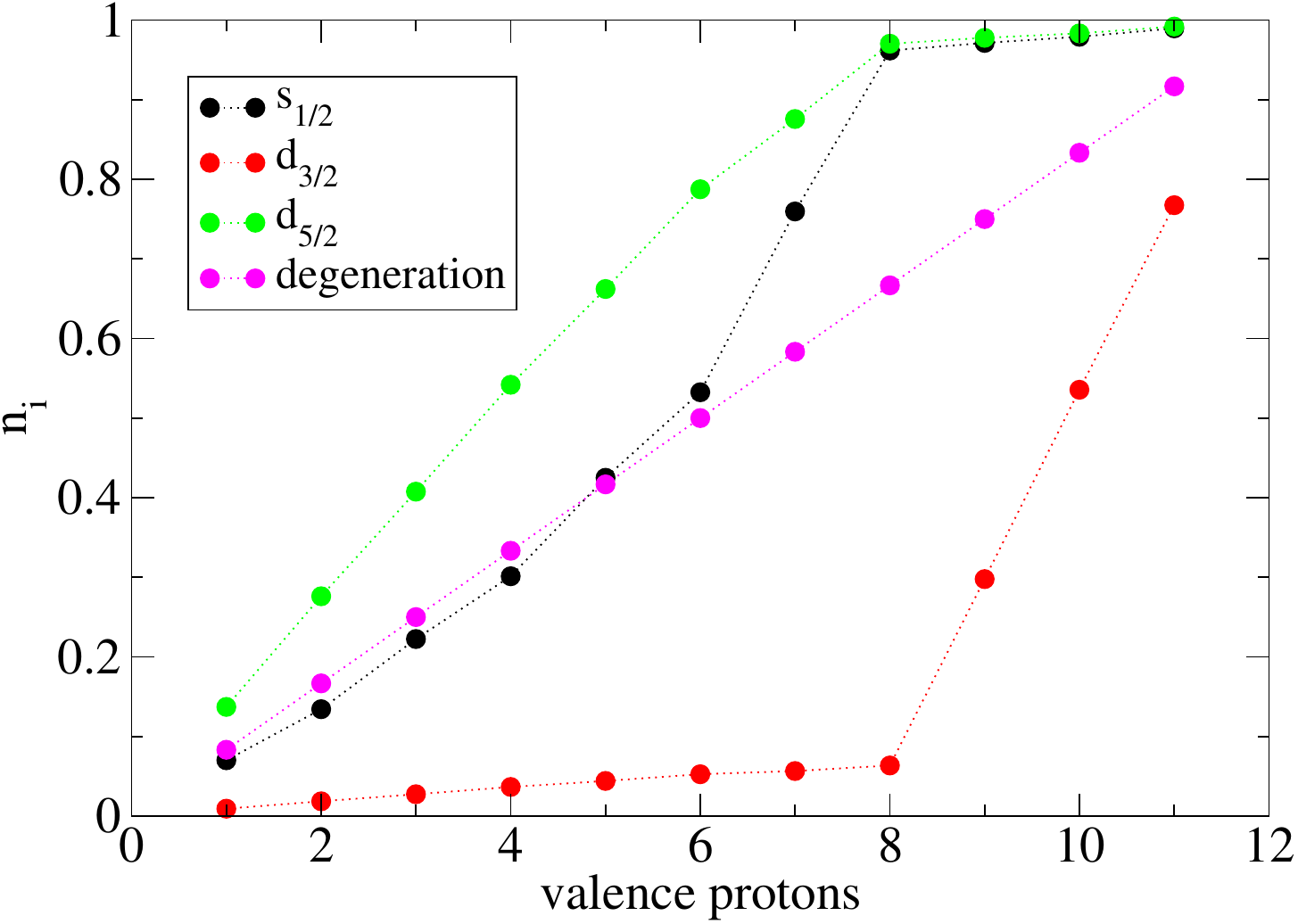}
\caption{\label{occup} Occupation numbers of modes with the given quantum numbers for the ground state of $N=Z$ nuclei. 
Green, black and red points refer to the SPEs of the USD interaction,
pink points refer to degenerate SPEs.
The straight lines in the figure are intended as guides to the eye.}
\end{figure}

\begin{figure}
\includegraphics[width=7.5cm]{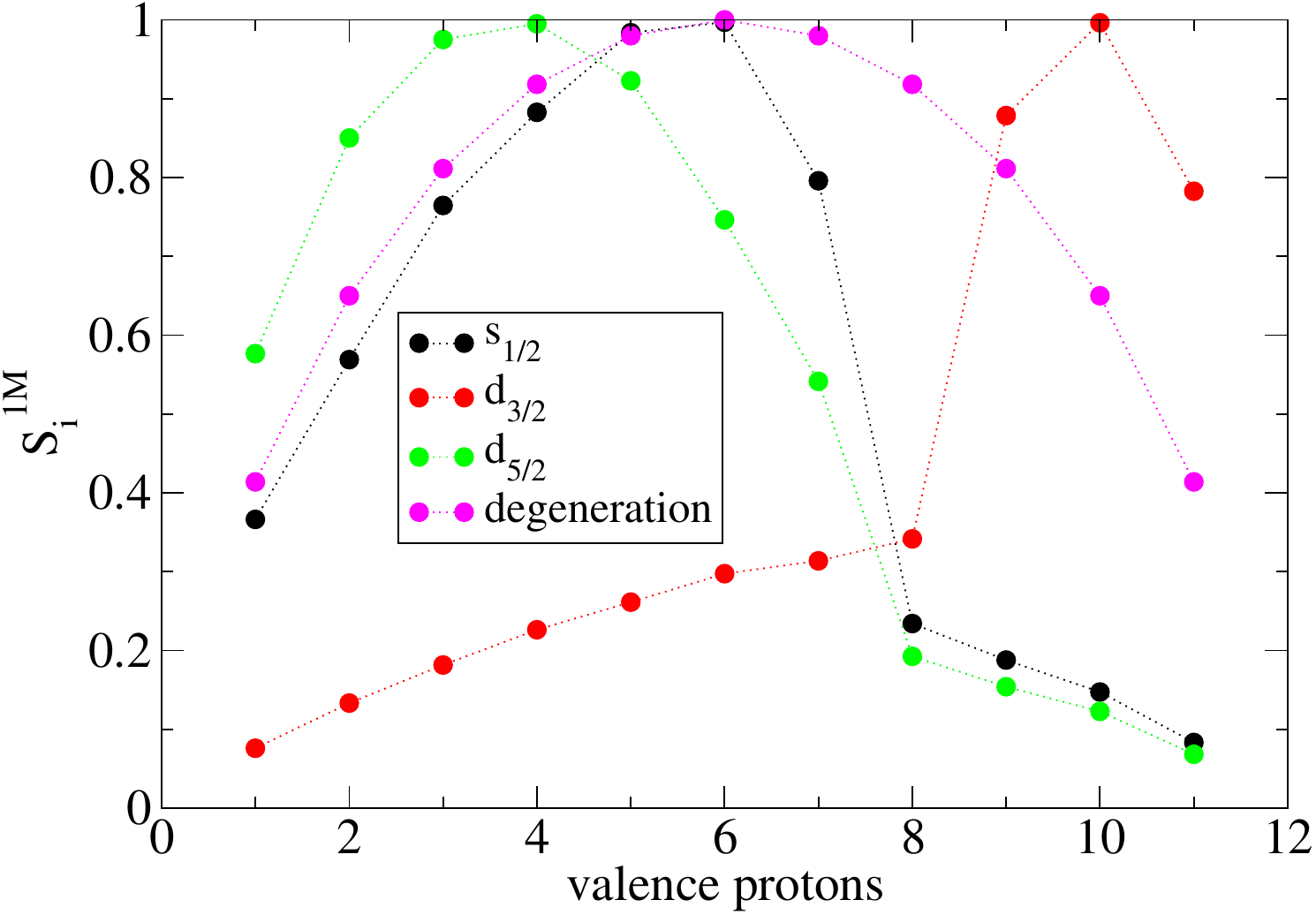}
\caption{\label{onemodes} One-mode entropies of modes 
with the given quantum numbers for the ground state of $N=Z$ nuclei. 
Green, black and red points refer to the SPEs of the USD interaction,
pink points refer to degenerate SPEs.
The straight lines in the figure are intended as guides to the eye.}
\end{figure}

One-mode entropies are studied for ground states of the Hamiltonian reviewed in Section \ref{sec2} 
for $sd$-shell nuclei with equal proton and neutron numbers.
Since the angular momenta of the ground states remain zero even for the applied nondegenerate SPEs,
due to the earlier discussed consequences of symmetries, 
one-mode entropies and occupation numbers can take only 3 different values for the $sd$ shell.
Figs. \ref{occup} and \ref{onemodes} show these values as a function of the number of valence protons.

For comparison, the case of degenerate SPEs is also plotted by pink data points. 
In Fig. \ref{occup} the pink points lie on a straight line, 
since in the case of degenerate SPEs the occupation numbers are proportional to the number of valence particles.
This also implies that in Fig. \ref{onemodes} the pink points lie on the graph of the function ${\rm h}(x)$, 
since the function ${\rm h}(x)$ gives the connection between 
one-mode entropies and occupation numbers (see Eq. (\ref{sidef})).

To interpret the results, we have to keep in mind the values of the SPEs of the USD interaction \cite{Brown1988}, 
that is,   -3.9478 MeV,  -3.1635 MeV and 1.6466 MeV for $d_\frac{5}{2}$,  $s_\frac{1}{2}$ and  $d_\frac{3}{2}$ orbitals,
 respectively.
For Fig. \ref{occup}, the sharp changes in the slopes of occupation numbers at the subshell closures 
can be considered the most direct prediction of the shell structure.
In the case of the closure of the $s_\frac{1}{2}$ subshell (that is, at the valence proton number 8), 
we can observe the sharp change in the occupation numbers both for $s_\frac{1}{2}$ and $d_\frac{3}{2}$ orbitals.
However, at the closure of the $d_\frac{5}{2}$ subshell (at the valence proton number 6) 
the changes in slopes for the orbitals $d_\frac{5}{2}$ and $s_\frac{1}{2}$ are milder; 
for the  $s_\frac{1}{2}$ orbitals the change is barely noticeable.
The given values of the SPEs may provide a possible explanation for this observation, 
since the difference between the SPEs is 6 times larger for the $d_\frac{3}{2}-s_\frac{1}{2}$ pair 
than for the $s_\frac{1}{2}-d_\frac{5}{2}$ pair.

Turning to the interpretation of one-mode entropies, 
we note that in general the interpretation of one-mode entropies is not trivial,
since the reason for a low one-mode entropy can be either the low occupancy or the high occupancy of the given mode.
This is a simple consequence of the nonlinear behavior of the function ${\rm h}(x)$ 
appearing in the definition of one-mode entropy (see Eq. (\ref{sidef})).
So one-mode entropy is maximal for a mode with occupation number $\frac{1}{2}$, 
and its value decreases as we move away from the $\frac{1}{2}$ value.
 
In the study of many-body problems, to see the impact of the residual interaction, 
it is often worthwhile to compare the properties of the obtained wave function
with the prediction of the independent particle model.
However, one-mode entropies become zero for a single Slater determinant constructed from the studied SP modes.
In order to obtain a very crude approximation, which is independent of the residual interaction and can be used as a reference point, 
it seems appropriate to consider a trial function 
that gives equal weight to those Slater determinants for which the sum of SPEs of the occupied SP orbitals is minimal.
In other words, we construct a linear combination of those Slater determinants 
for which the one-body term of the Hamiltonian is minimal, using coefficients of equal magnitude.
Henceforth, we will refer to this wave function as a  ``naive trial function''.

We note that each Slater determinant of the naive trial function 
contains the same number of orbitals of a subshell.
This  implies that for the naive trial function for each mode of a subshell we obtain the same occupation number,
which is the ratio of the number of filled orbitals of the subshell 
to the total number of orbitals of the subshell.
For example, for 11 valence protons the occupation number for the modes of the $d_\frac{3}{2}$ proton subshell is $\frac{3}{4}$, 
since in this case in the naive  trial function 
there are 3 filled $d_\frac{3}{2}$ proton orbitals in every Slater determinant and the 
$d_\frac{3}{2}$ subshell contains 4 orbitals. 

\begin{figure}
\includegraphics[width=8.5cm]{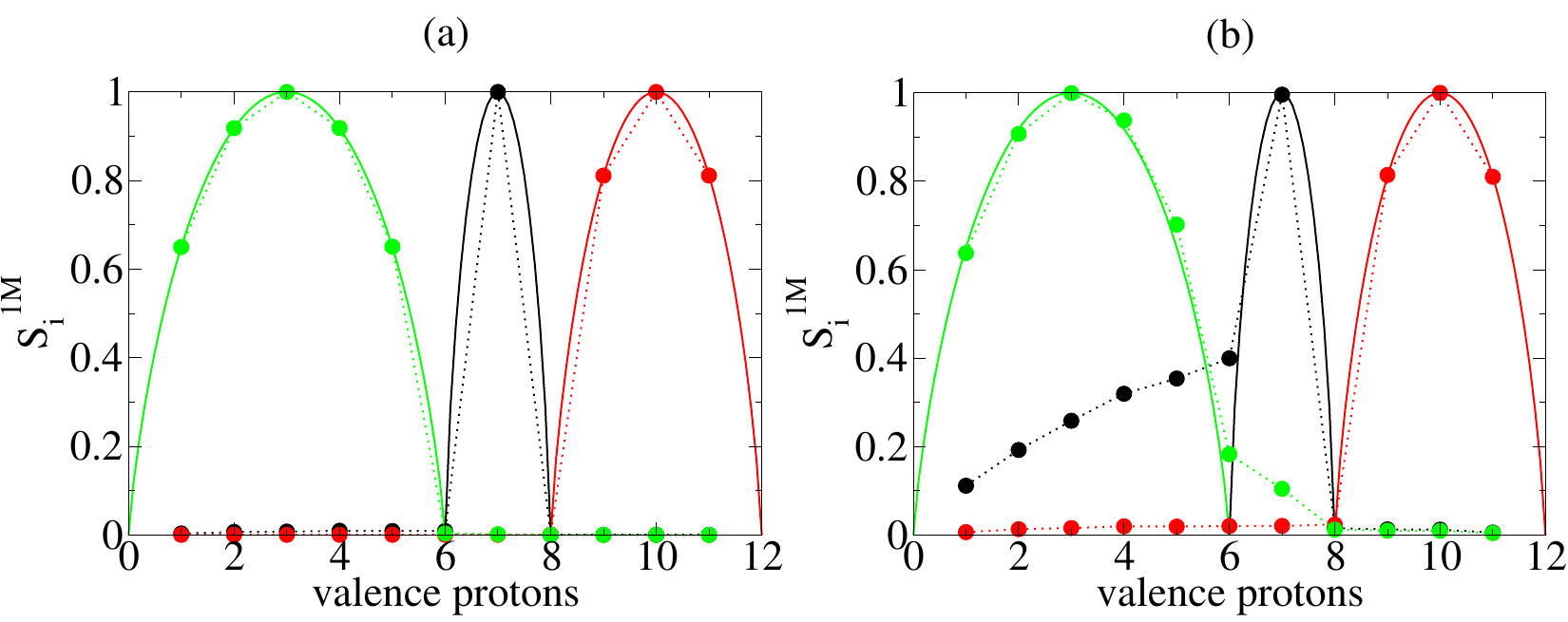}
\caption{\label{simplemodel} Predictions based on the naive trial function 
 for the one-mode entropies of the ground state of $N=Z$ nuclei. 
The lines in the figure are intended as guides to the eye.
In parts (a) and (b) the data points denote results 
when the strength of the two-body interaction is $G$=0.01 MeV and $G$=0.2 MeV, respectively. 
}
\end{figure}

For the naive trial function 
the one-mode entropies are zero at every subshell closure,
and reach their maxima at half-filled subshells, so we can conclude that shell structure favors 
one-mode entropies centered at the half-filled subshells.
Fig. \ref{simplemodel} shows the predictions of the naive trial function 
for the one-mode entropies and the results of calculations  
in which the values of the parameter $G$ are chosen to be 0.01 MeV and 0.2 MeV.
It demonstrates that the naive trial function  
provides a reasonable estimate for the one-mode entropies 
if the strength of the interaction is weak.

Comparing the actual values of one-mode entropies in Fig. \ref{onemodes} and the predictions of Fig. \ref{simplemodel},
we can see that the naive trial function gives some suggestions for the qualitative behavior of one-mode entropies, 
but substantial deviations occur due to the residual interaction. 
The relative success of the predictions based on the naive trial function  
shows the significance of the shell structure for the one-mode entropies, 
and raises the possibility that one-mode entropies can also detect the shell closure.

Finally, entanglement measures of the whole system are discussed.
Since the SP basis of the $sd$ shell is multiplicity-free, 
for the discussed zero angular momentum and zero isospin projection cases total correlation 
and one-body entanglement entropy coincide. 
Fig. \ref{S1B} plots their common value as a function of the number of valence protons 
both for degenerate SPEs and for the nondegenerate SPEs of the USD interaction.
This figure shows that one-body entanglement entropy detects the $s_\frac{1}{2}$ subshell closure at valence proton number 8, 
but does not detect the $d_\frac{5}{2}$ subshell closure at valence proton number 6.
One possible reason for this is that the energy gaps between the subshells significantly differ.

\section{\label{sec5} Two-mode and four-mode correlations}

Another simple possibility for the partitioning is to consider two subsystems 
such that one of the subsystems is constituted by two modes and the other subsystem contains the rest of the modes. 
This  subsystem is described by the two-mode reduced density matrix $\rho^{\rm{2M}}_{(i,j)}$ 
\cite{Barcza2015,Tullio2018,Robin2021,Amosov2017}, 
where $i$ and $j$ are the indices of the modes.

The explicit form of this matrix is
\beq
\rho^{\rm{2M}}_{(i,j)}=
\left(
\begin{array}{cccc}
\langle c_i^\dagger c_i c_j^\dagger c_j \rangle & 0 &0 & 0 \\
0& \langle c_i^\dagger c_i  c_j c_j^\dagger \rangle &\langle  c_j^\dagger c_i \rangle & 0 \\
0&  \langle c_i^\dagger  c_j \rangle &\langle  c_i c_i^\dagger c_j^\dagger c_j \rangle & 0 \\
0& 0 &0 & \langle c_i c_i^\dagger   c_j c_j^\dagger \rangle \\
\end{array}
\right),
\eeq
where the diagonal elements are determined by the mode occupation number operators:
\bea
c_i^\dagger c_i c_j^\dagger c_j &=&\hat n_i \hat n_j, \nn 
c_i^\dagger c_i  c_j c_j^\dagger&=&(1-\hat n_i)\hat n_j, \nn 
c_i c_i^\dagger c_j^\dagger c_j &=&\hat n_i(1-\hat n_j),  \nn 
c_i c_i^\dagger   c_j c_j^\dagger &=&(1-\hat n_i)(1-\hat n_j).
\eea 

Considering our two-mode subsystem, 
the entanglement between the selected two modes and the rest of the modes 
can be characterized 
by the two-mode entropy $S^{\rm 2M}_{(i,j)}$, which is defined as the entropy of the two-mode reduced density matrix, 
that is,
 \bea
S^{\rm 2M}_{(i,j)}\equiv{\rm Tr~}{\rm H}(\rho^{\rm 2M}_{(i,j)}). 
\eea

To characterize correlations between the two modes, 
it is worthwhile to introduce the mutual information (MI) \cite{Rissler2006,Szalay2015} by the definition
\beq\label{mif}
I_{i,j}\equiv S^{\rm 1M}_{i}+S^{\rm 1M}_{j}-S^{\rm 2M}_{i,j}.
\eeq

Next, we fix an ordering for the 24 modes of the $sd$ shell, 
in order that the modes can be referred to by a single index. 
The chosen ordering is given in Table \ref{ordering}.

\begin{table}[t]
\caption{\label{ordering}
Ordering of the modes in the $sd$ shell.
Within each subshell, the modes are ordered
according to increasing $j_z$.}
\begin{ruledtabular}
\begin{tabular}{ccc}
 & \multicolumn{2}{c}{Mode indices} \\
\cline{2-3}
\noalign{\vskip 3pt}
Subshell & Protons & Neutrons \\
\hline
$s_{1/2}$ & 1--2  & 13--14 \\
$d_{3/2}$ & 3--6  & 15--18 \\
$d_{5/2}$ & 7--12 & 19--24 \\
\end{tabular}
\end{ruledtabular}
\end{table}

\subsection{\label{subsec5.1} Correlations in the model with degenerate SPEs}

Similarly to the previous section, we begin the discussion with the case of degenerate SPEs.
Before the general discussion we would like to emphasize that
the following general observations do not fully apply to the two-nucleon and two-hole states. 
From the viewpoint of two-mode correlations these states are very specific, since in these cases
the number of valence nucleons imposes constraints on the observable two-mode correlation patterns.
For example, for a two-nucleon state with two unlike nucleons, for all proton--proton and neutron--neutron $(i,j)$ mode pairs,
$\langle \hat n_i \hat n_j\rangle=0$, that is, the common occupation numbers are zero.

\begin{figure*}
\includegraphics[width=14.cm]{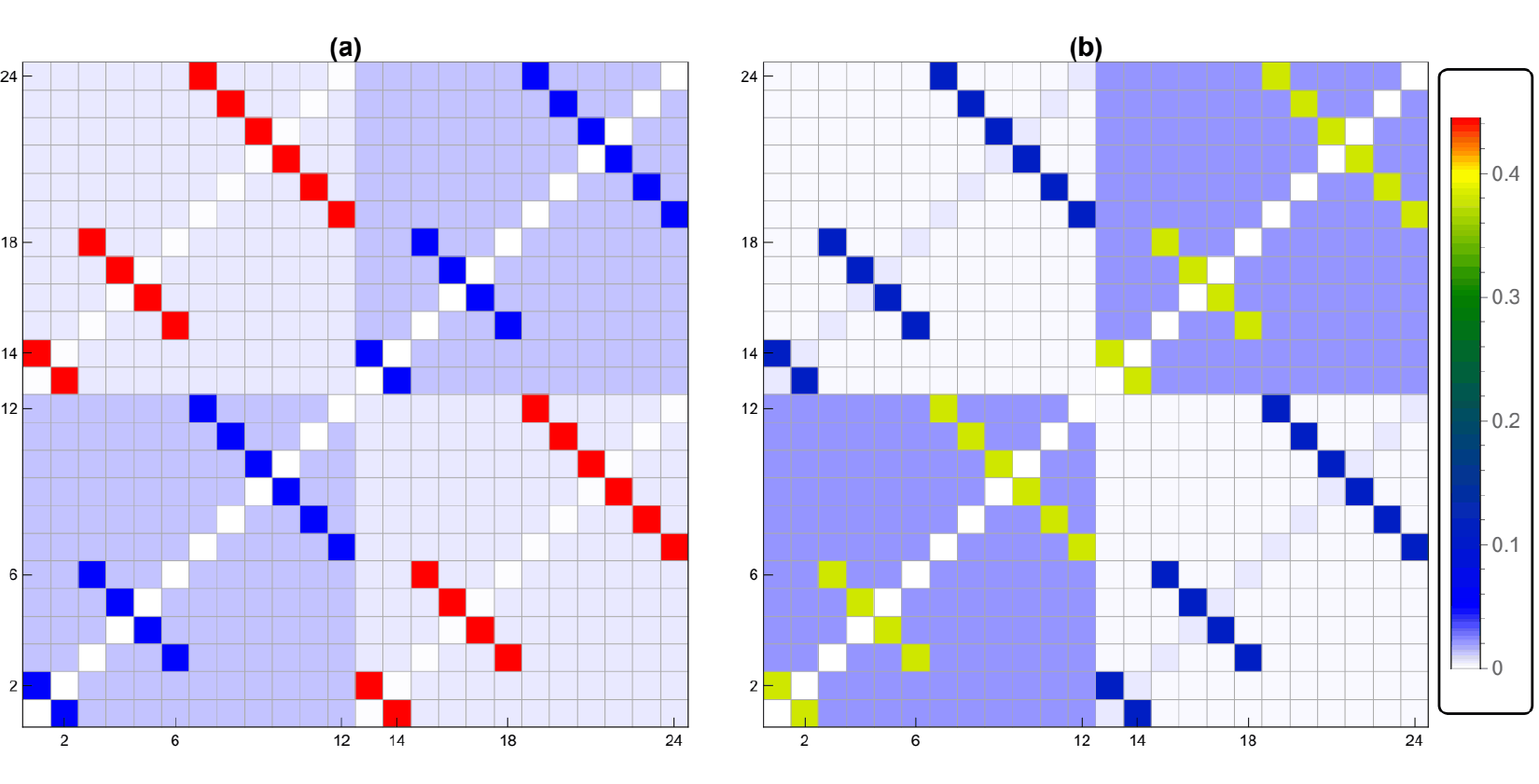}
\caption{\label{MIdegenerate}  MIs of the wave functions of the ground states 
of $^{26}$Al (a) and $^{28}$Si (b) in the case of degenerate SPEs. The axes show the indices of the modes, 
for details see the main text.
}
\end{figure*}

Turning to the study of the MIs of the ground states, 
the most striking results are the outstanding values for the mode pairs that compose the elementary pairs, 
defined in Section \ref{sec3}.
These values refer to the vividly colored cells 
along the northwest-southeast direction of Fig. \ref{MIdegenerate}.

In Fig. \ref{MIdegenerate} the white coloring of the main diagonal denotes that
MIs are not defined for the $i=j$ cases.
With regard to Fig. \ref{MIdegenerate}, we note that
the chosen indexing of modes 
groups the modes according to nucleon types and subshells,
so it reflects the subshell structure.
The plotted matrix decomposes into four submatrices that describe the neutron--proton, neutron--neutron, proton--proton
and proton--neutron sectors; furthermore, mode pairs whose members both have the same $j$ quantum number
form blocks along the main diagonal of each sector.
So there are $2\times2$,  $4\times4$ and $6\times6$ blocks along the diagonals, which
refer to the $s_{\frac{1}{2}}$, $d_{\frac{3}{2}}$ and $d_{\frac{5}{2}}$ subshells.
The vividly colored cells  along the northwest-southeast direction of Fig. \ref{MIdegenerate}  
are just the anti-diagonal elements of these blocks of the matrix.

Considering the MIs, the high values for elementary mode pairs 
provide a characteristic pattern for the isovector pairing interaction that 
is also observed for the other self-conjugate nuclei of the $sd$ shell,
except for two-nucleon and two-hole nuclei, 
for which the high values in the proton--proton and neutron--neutron sectors are absent.
The explanation for these high values probably lies in the fact  
that the Slater determinants of the analytical solutions can be expressed as products of elementary pair operators.
However, the identity in Eq. (\ref{identity}) makes the analytical study of solutions
very difficult, so we cannot derive analytical formulas for the MIs to study this conjecture in detail. 

\begin{figure}
\includegraphics[width=7.5cm]{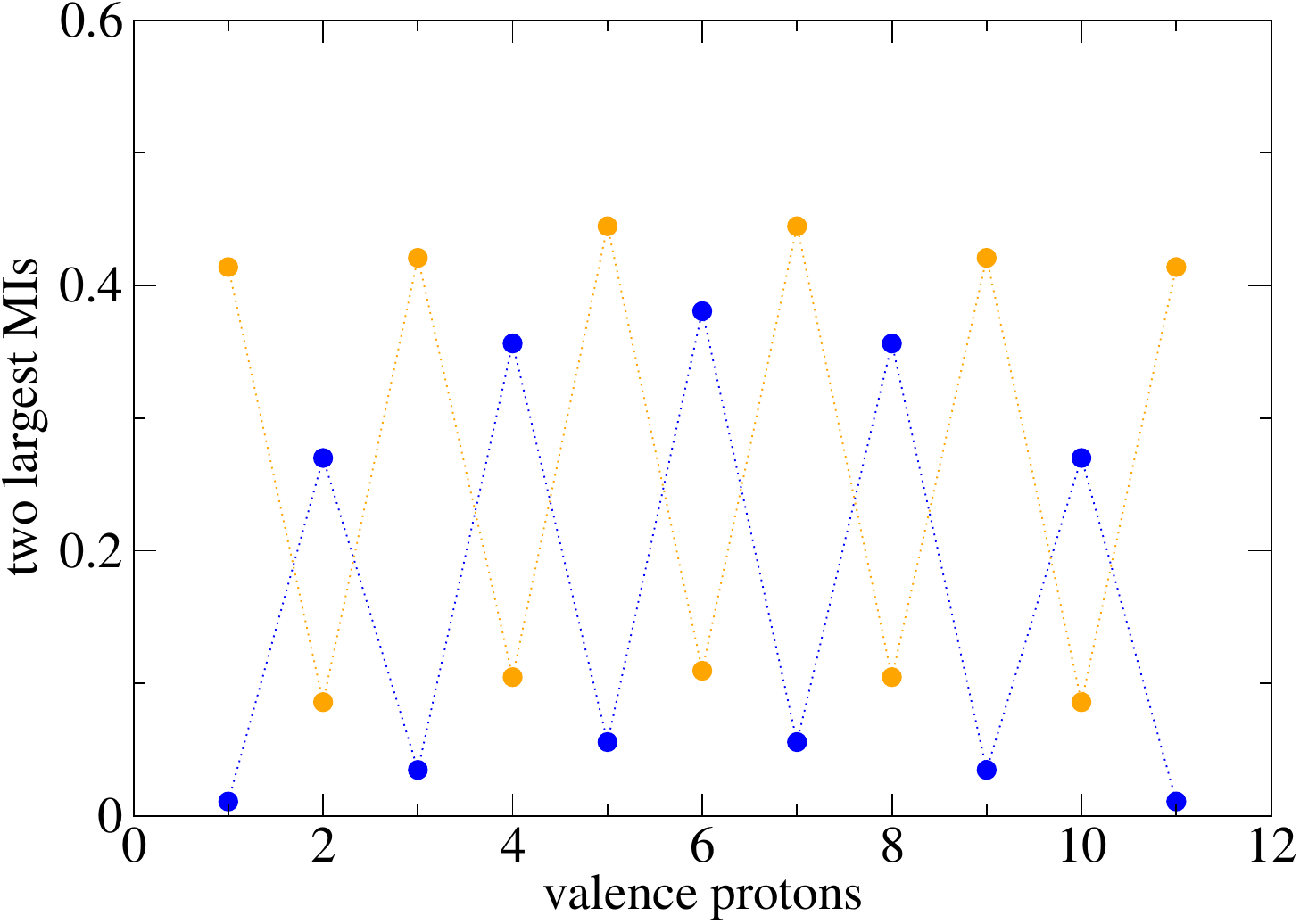}
\caption{\label{staggering}  
The values of the two largest MIs for the wave functions of the ground states 
of self-conjugate nuclei. The horizontal axis shows the mass number of the nucleus; the blue line refers to like elementary mode pairs,
the brown line refers to unlike elementary mode pairs. 
}
\end{figure}

In the case of degenerate SPEs  
we can observe that
the MIs of all elementary unlike mode pairs are the same 
and the MIs of all elementary like mode pairs are the same.
However, it can be observed that the MIs of unlike mode pairs and 
the MIs of like mode pairs are different. 
In addition, an odd-even staggering effect can be observed in the values of MIs.
In Fig.  \ref{MIdegenerate} we chose an odd-odd and an even-even nucleus to demonstrate this effect.
In the case of the investigated ground states for odd-odd nuclei the largest MIs belong to unlike mode pairs, 
while for even-even nuclei the largest MIs belong to like mode pairs.
Fig.  \ref{staggering} demonstrates this staggering for degenerate SPEs, but we note that
a similar pattern can also be observed in the cases of nondegenerate SPEs.

To make the results even clearer, we illustrate the MIs by weighted graphs, 
whose vertices refer to the modes, and the weights of their edges refer to the MIs of the mode pairs, 
that is, the adjacency matrix of the graphs is $I_{ij}$ (Eq. (\ref{mif})). 
In graph theory and network analysis an important  objective is to identify the most important edges of a weighted graph 
and remove less important ones while preserving its essential structure. 
This is a well-developed subject in graph theory, usually called weighted network sparsification or network backbone extraction. 
In the context of the illustration of the graph, this issue manifests itself in the fact that if we display each edge in the same way 
we get a complete graph carrying no information, 
so neglecting edges with low weight would be desirable to gain insight into the structure of the highest correlations.
However, an arbitrary rule for the cutoff can lead to incorrect interpretations.
Here we present an algorithm for the MI graph to deal with this problem.

\begin{figure*}
\includegraphics[width=14cm]{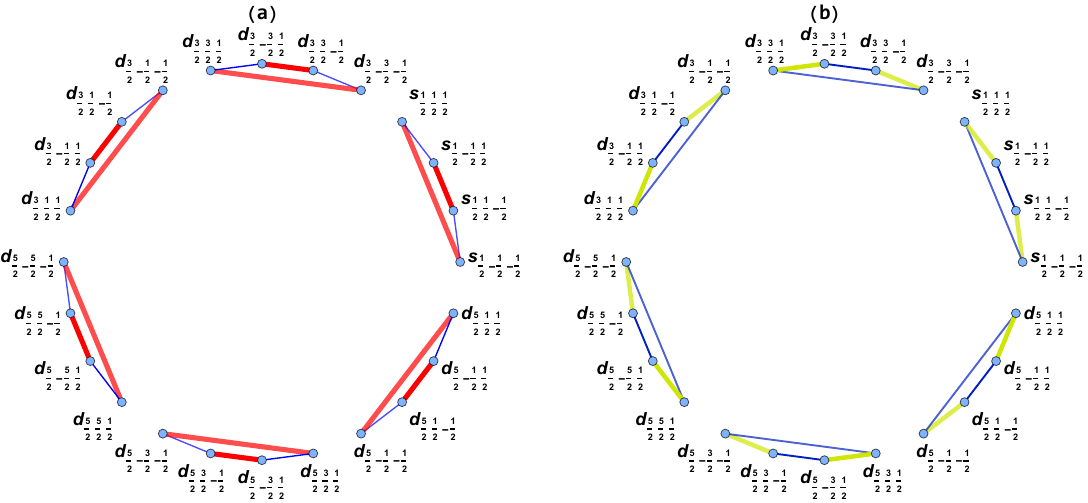}
\caption{\label{graphdegenerate}  The graph representation  of the disparity-filtered MIs
for the wave functions of the ground states of $^{26}$Al (a) and $^{28}$Si (b) in the case of degenerate SPEs. 
Lower indices refer to the $j$, $j_z$ and $t_z$ quantum numbers. 
The color scheme is given in Fig. \ref{MIdegenerate}.
}
\end{figure*}

To identify the most relevant correlations between SP modes, 
we employ the disparity filter introduced  in  \cite{Serrano2009}. 
This method extracts the backbone of a weighted network
by comparing the relative importance of each edge with a statistical null model for the local distribution of edge weights.

We consider the MI matrix, whose elements are $I_{i,j}$, and for each vertex \(i\) we define its strength
\bea
 s_i=\sum_{j\ne i}I_{ij}, 
\eea 
the degree \(4\Omega-1\), and for each edge that is incident to the vertex $i$ we define the normalized edge weight \(p_{ij}\) as
\bea
p_{ij}=\frac{I_{ij}}{s_i}. 
\eea

In our graph for each vertex the number of edges connected to it, that is, the degree of the vertex, is $4\Omega-1$.
The null model assumes that the \(4\Omega-1\) normalized weights associated with vertex \(i\) 
are obtained by randomly partitioning the unit interval into $4\Omega-1$ segments. 

The statistical significance of the edge \((i,j)\), evaluated from vertex \(i\), is determined by
\bea
\alpha_{ij}
&=&1-(4\Omega-2)\int_0^{p_{ij}}
(1-x)^{4\Omega-3}\,dx \nonumber \\
&=&(1-p_{ij})^{4\Omega-2}.
\eea

Since \(p_{ij}\) and \(p_{ji}\) are generally different, 
the statistical significance of an edge is evaluated independently at its two endpoints.
A prescribed significance level $\alpha_0$ is given and we retain an edge
only if it is significant for both nodes, $\max(\alpha_{ij},\alpha_{ji})<\alpha_0$
(the AND rule of Ref.~\cite{Serrano2009}), rather than for at least one of them
(the OR rule used in the original application). 
The AND rule is discussed in the Supplementary Information of Ref.~\cite{Serrano2009}. 

In the present calculations, we adopt \(\alpha_0=0.15\). 
The disparity filter is applied directly to the original MI matrix, and the retained edges preserve their original weights. 
In contrast to a global weight threshold, this method takes into account the local distribution of correlations 
and may therefore retain relatively weak edges that represent a substantial fraction of the total strength of a particular vertex. 
The resulting weighted graph is referred to as the disparity-filtered MI backbone.

This procedure yields the graphs of Fig. \ref{graphdegenerate}, 
where a more compact notation is introduced for the modes to improve the readability of the figures.
Henceforth the modes of the $sd$ shell are also denoted as $s_{j,j_z,t_z}$ and $d_{j,j_z,t_z}$, where 
$s$ and $d$ refer to $l=0$ and $l=2$, respectively, and lower indices give the other quantum numbers. 
In addition, we fix the convention that $t_z=-\frac{1}{2}$ refers to the proton modes.
In the present study for the figures that contain graphs we apply
the IGraph \cite{IGraph1,IGraph2} interface for Mathematica \cite{Mathematica}.

At this point, following \cite{Richardson1966}, we partition the modes into groups of four, 
such that the elements in each group share the same $n$, $l$, $j$ and $\vert j_z  \vert$ values,
and differ only in the sign of their $j_z$ or $t_z$ quantum numbers.
Henceforth,  these 4-element groups of modes are referred to as mode quartets.
It is very important not to confuse this concept with other similar concepts used in nuclear physics.
So it is emphasized that in this paper a mode quartet means only a 4-element set of modes, 
not a special expression of second-quantized operators.

Using this concept, 
the most evident correlation pattern in Fig. \ref{graphdegenerate}
can be phrased as follows: the four vertices of any quadrilateral correspond to the four members of a mode quartet.
The sides of these quadrilaterals correspond to the possible two-mode combinations 
for which the sum of the $j_z$ quantum numbers of the two modes is zero, that is, to the elementary mode pairs.
The graphs of Fig. \ref{graphdegenerate} demonstrate
that the largest correlations 
are among the members of the mode quartets. 
Fig. \ref{graphdegenerate} also illustrates that in odd-odd nuclei the largest correlations 
are between the members of the unlike elementary mode pairs, 
whereas in even-even nuclei the largest correlations 
are between the members of the like elementary mode pairs.
Considering that Clebsch-Gordan coefficients belonging to the  $J=0$ coupling have the same absolute value,
in the case of even-even nuclei the displayed quartets of modes hint at the quartet condensate form of the wave function, 
see Eq. (\ref{analyticform}).
 
\subsection{\label{subsec5.2} Correlations in the model with nondegenerate SPEs}

\begin{figure*}
\includegraphics[width=14cm]{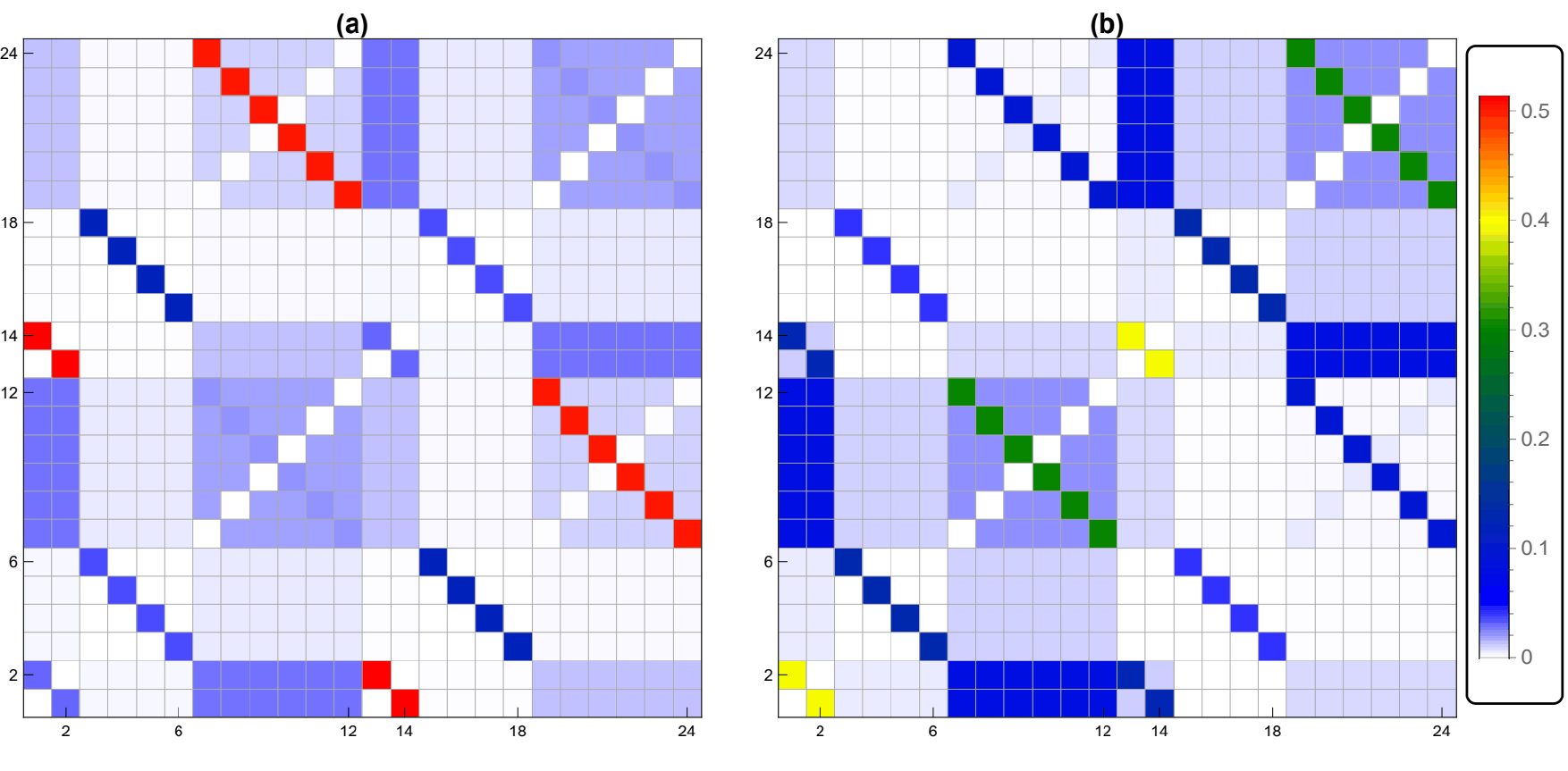}
\caption{\label{MInondegenerate}  
MIs of the wave functions of the ground states 
of $^{26}$Al (a) and $^{28}$Si (b) in the case of SPEs of the USD interaction. The axes show the indices of the modes.
}
\end{figure*}

We continue the analysis of the MIs by considering the cases of nondegenerate SPEs.
These models are more sophisticated since in these cases the
SPEs describing the mean field and the isovector pairing describing the residual interaction
 together lead to the observed correlations.
In Fig.  \ref{MInondegenerate} the MIs, obtained with USD SPEs,
are plotted for the two nuclei considered earlier.

The most striking observation is that the previously observed characteristic pattern, 
induced by the prominent role of elementary mode pairs,
is still recognizable, in spite of the different SPEs, that is, the 
SPEs of the spin-orbit coupled SP orbitals do not destroy the correlation pattern.
This is likely a consequence of the fact that the TBMEs of the studied isovector pairing do not couple different subshells. 

\begin{figure}
\includegraphics[scale=0.8]{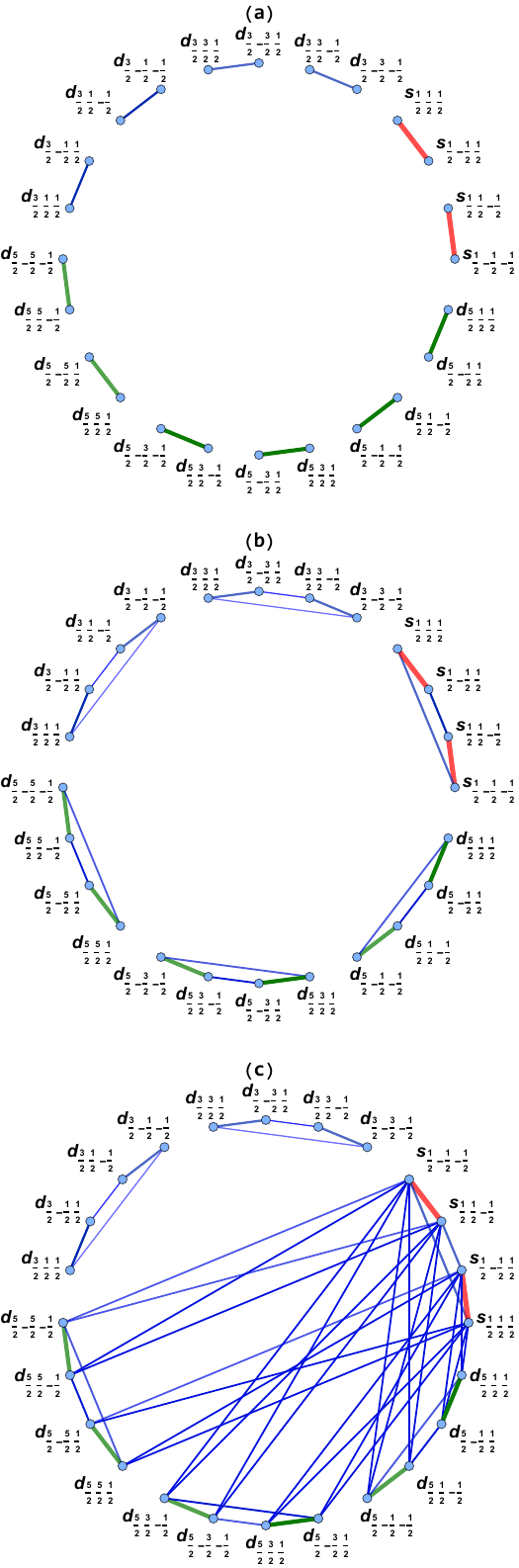}
\caption{\label{graphnodegenerate} 
The graph representation  of the  disparity-filtered MI matrix of the ground state of
$^{28}$Si  in the case of SPEs of the USD interaction. The significance levels are  0.01, 0.07 and 0.19 for parts (a), (b) and (c).
Lower indices refer to the $j$, $j_z$ and $t_z$ quantum numbers. The color scheme is given in Fig. \ref{MInondegenerate}.
}
\end{figure}

The effect of shell structure is manifested in the fact that bands associated with the subshells occur in the figure.
The highest MIs belong to the $d_\frac{5}{2}$ subshells; 
the lowest MIs belong to the $d_\frac{3}{2}$ subshells.
This can be predicted from the values of the one-mode entropies.
From Fig. \ref{onemodes} we can read that for the nuclei of Fig. $\ref{MInondegenerate}$ 
the highest one-mode entropies belong to the $d_\frac{5}{2}$ subshell;
the lowest one-mode entropies belong to the $d_\frac{3}{2}$ subshell.

\begin{table}[t]
\caption{\label{mi-groups}Growth of the disparity backbone of the MI graph of
$^{28}$Si (nondegenerate SPEs) with the significance
level $\alpha_0$. For each representative value of $\alpha_0$ the table gives
the number of retained edges, the fraction $R$ of the total MI weight carried
by them, and the edges that enter the backbone
at that step. Any $\alpha_0$ between two consecutive thresholds yields the same
backbone.}
\begin{ruledtabular}
\begin{tabular}{lccp{0.36\columnwidth}}
$\alpha_0$ & Edges & $R$ (\%) & Group of edges added \\
\hline
0.01 & 12 & 42 & PP and NN elementary pairs, all subshells \\
0.03 & 16 & 45 & PN elementary pairs, $d_{3/2}$ \\
0.06 & 22 & 53 & PN elementary pairs, $d_{5/2}$ \\
0.07 & 24 & 56 & PN elementary pairs, $s_{1/2}$ \\
0.19 & 48 & 82 & $d_{5/2}$--$s_{1/2}$ links between like nucleons
                 (pair scattering) \\
\end{tabular}
\end{ruledtabular}
\end{table}

Fig.~\ref{graphnodegenerate} shows the MI graph for nondegenerate SPEs at
three values of the significance level $\alpha_0$, which controls how many
edges survive the disparity filter. To quantify how much of the correlation
the backbone retains, we introduce the total weight of the graph,
$W=\sum_{i<j} I_{ij}=\frac{1}{2}\sum_i s_i$, and the ratio $R$ of the summed
weights of the retained edges to $W$. Table~\ref{mi-groups} lists the number
of retained edges and $R$, together with the groups of edges that enter the
backbone as $\alpha_0$ increases. 
Edges enter the backbone in groups, and any $\alpha_0$ between two consecutive
thresholds gives the same backbone. The values of $\alpha_0$ in
Table~\ref{mi-groups} are representative values within these intervals, not
the thresholds themselves.

At $\alpha_0=0.01$ [Fig.~\ref{graphnodegenerate}(a)] only elementary PP and NN pairs are connected. As
$\alpha_0$ increases,  elementary PN pairs enter, first for $d_{3/2}$, then for $d_{5/2}$ and finally for
$s_{1/2}$. For $\alpha_0$ from about $0.07$ up to $0.168$
[Fig.~\ref{graphnodegenerate}(b)] the backbone consists of six disconnected
blocks, one for each $(j,|j_z|)$; the $d_{5/2}$, $d_{3/2}$ and $s_{1/2}$
subshells contribute three, two and one block, respectively. Each block is a
quartet of modes connected by a
four-cycle of two like-particle and two proton--neutron edges. 
The proton--neutron edges show
that protons and neutrons are entangled: if the ground state were a product of
proton and neutron wave functions, all proton--neutron MIs
would vanish.

Links between different blocks do exist, for example between $d_{5/2}$ and
$s_{1/2}$ states, generated by like-particle pairs scattering from one
subshell to the other. Each of these links is, however, weak compared with the
pair links inside its own block, so the disparity filter removes these links. 
They enter the backbone at $\alpha_0\approx 0.168$
[Fig.~\ref{graphnodegenerate}(c)], where every $s_{1/2}$ state becomes
connected to all $d_{5/2}$ states with the same isospin projection. This step
adds 24 edges at once and raises $R$ from 56\% to 82\%, the largest jump in
Table~\ref{mi-groups}. It reflects a single physical process, the scattering
of pairs between the two nearly degenerate subshells $d_{5/2}$ and $s_{1/2}$,
and not numerical noise. Since the six-quartet structure persists over the
whole interval $0.07\lesssim\alpha_0\lesssim 0.168$, we regard it as the
backbone that best characterizes the MI graph.

The disconnected blocks in Fig.~\ref{graphnodegenerate}(b) must not, however,
be interpreted as independent parts of the wave function.  The isovector pairing ground state  is
a coherent superposition, but every two-mode reduced
density matrix is diagonal (particle number, $j_z$, $t_z$ and seniority are
conserved), so $I_{ij}$ depends only on $\langle n_i\rangle$,
$\langle n_j\rangle$ and $\langle n_i n_j\rangle$ and cannot detect this coherence. 
The MI graph of the single modes therefore shows how each block is
built internally, namely its pair content and isovector structure, while a
disconnected backbone only indicates that the pair links inside each block
dominate locally. The blocks themselves are strongly entangled with one
another. 

When the disparity filter is applied to an MI graph, the
backbone generally changes in discrete steps as $\alpha_0$ is varied 
and edges enter as separate groups. 
A single graph at an arbitrarily chosen $\alpha_0$ is therefore not a
sufficient characterization of the state. We recommend determining the complete
sequence of thresholds at which groups of edges enter the backbone, together
with the number of retained edges and the fraction $R$ of the total MI weight
at each step, and showing the backbone at a representative $\alpha_0$ inside
each wide interval. Different systems, or different Hamiltonians for the same
system, should then be compared through these threshold sequences, namely the
order in which the groups appear and the widths of the intervals, rather than
through graphs at a common $\alpha_0$. A fixed $\alpha_0$ can fall on different
sides of a threshold in different systems and produce spurious differences.
Finally, in studying the MIs, the rule for undirected edges (AND or OR) and the
parameters of the Hamiltonian should be kept the same throughout, so that
differences between backbones reflect differences in the wave functions.

\begin{figure*}
\includegraphics[width=14 cm]{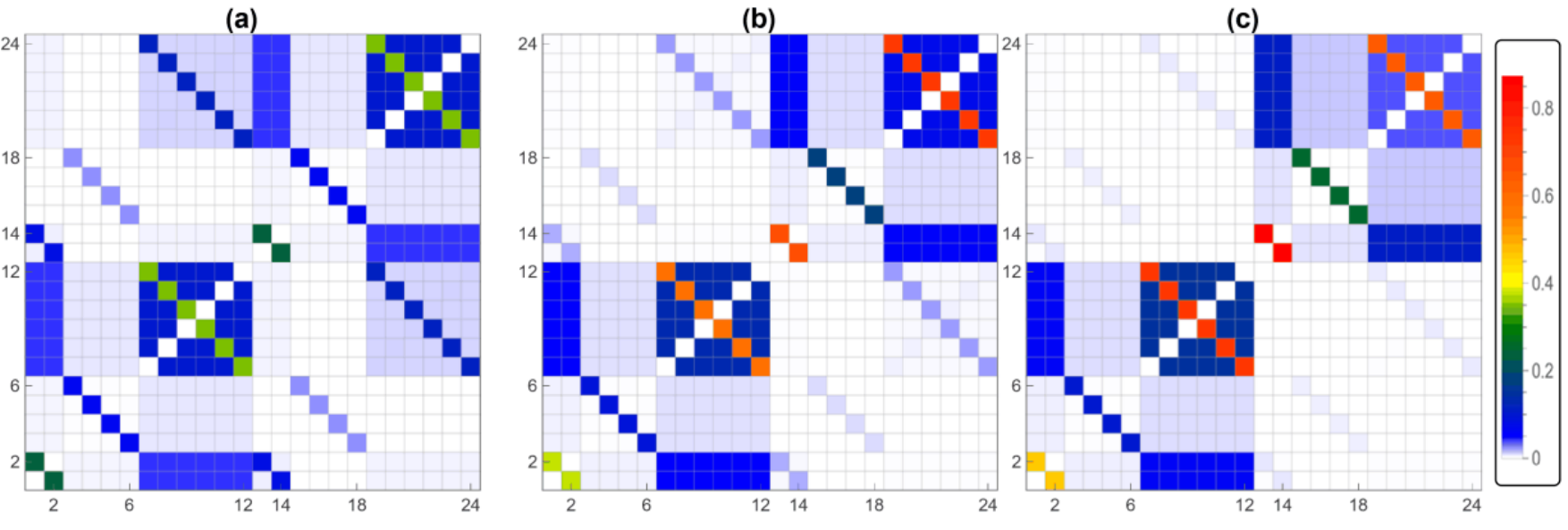}
\caption{\label{massnumberdependence}  
MIs of the wave functions of the ground states 
of $^{20}$Ne (a), $^{22}$Ne (b) and $^{24}$Ne (c) in the case of SPEs of the USD interaction. 
The axes show the indices of the modes.
}
\end{figure*}

In the next part we go beyond the self-conjugate nuclei 
to study the dependence of MIs on the ratio of protons to neutrons.
In Fig. \ref{massnumberdependence} we plot the MIs for different Ne isotopes.
It can be concluded that with increasing neutron number the MIs increase in the sector of like mode pairs 
and decrease in the sector of unlike mode pairs.
It is interesting that with increasing neutron number, correlations are enhanced
not only in the neutron--neutron mode pairs, but also in the proton--proton mode pairs, although to a lesser extent.

Next, we give an overview of the concept of seniority \cite{Richardson1966}, which
helps to explore further fundamental consequences of correlations.
Seniority operators can be defined \cite{Richardson1966} as
\bea
\hat \nu_{n,l,j,j_z,t_z}&\equiv&
\hat n_{n,l,j,j_z,t_z}-\hat n_{n,l,j,-j_z,t_z}, \nonumber\\
\hat \nu_{n,l,j,j_z}&\equiv&\hat \nu_{n,l,j,j_z,\frac{1}{2}}+\hat \nu_{n,l,j,j_z,-\frac{1}{2}}, 
\eea
where 
\bea
\hat n_{n,l,j,j_z,t_z}&\equiv&c^\dagger_{n,l,j,j_z,t_z}c_{n,l,j,j_z,t_z}.
\eea
The benefit of the seniority operators arises from the observation that
they commute with the Hamiltonian, so 
their eigenvalues can characterize the energy eigenstates 
(assuming that states with different eigenvalues are not degenerate). 
Henceforth, for the studied state the eigenvalues of the seniority operators
are denoted as $\nu_{n,l,j,j_z,t_z}$ and $\nu_{n,l,j,j_z}$. 
The seniority quantum number $\nu$ is defined by the eigenvalues  $\nu_{n,l,j,j_z}$
as
\beq
\nu \equiv \sum_{n,l,j,j_z,j_z>0} \vert \nu_{n,l,j,j_z} \vert.
\eeq

The $\nu=0$ condition imposes strong constraints on the correlations.
In general, considering four arbitrary modes,  
Slater determinants would be categorized into 16 groups, based on the occupancy of the four modes.
However, considering a given mode quartet,
the Slater determinants occurring in a wave function with $\nu=0$
can belong to only six groups \cite{Richardson1966}, which are listed in Table \ref{tabnu0}.
In common terminology, this means that for $\nu=0$ there is no unpaired nucleon in the wave function.

\begin{table}
\caption{\label{tabnu0} In the case of $\nu=0$ states the six classes of Slater determinants based on the occupancy of modes 
which belong to a fixed mode quartet, that is, the modes
share the same $n$, $l$, $j$ and $\vert j_z \vert$ values. 
The columns of the table refer to the four possible values of the $j_z$ and $t_z$ quantum numbers.
Numbers show the occupation for the given mode: 1 means that Slater determinants of the class contain the given mode,
0 means that they do not.}
\begin{ruledtabular}
\begin{tabular}{ccccc}
 & \multicolumn{2}{c}{$t_z=-1/2$}
 & \multicolumn{2}{c}{$t_z=+1/2$} \\
\cmidrule(lr){2-3}\cmidrule(lr){4-5}
Type & $j_z$ & $-j_z$ & $j_z$ & $-j_z$ \\
\hline
I   & 0 & 0 & 0 & 0 \\
II  & 0 & 0 & 1 & 1 \\
III & 0 & 1 & 1 & 0 \\
IV  & 1 & 0 & 0 & 1 \\
V   & 1 & 1 & 0 & 0 \\
VI  & 1 & 1 & 1 & 1 \\
\end{tabular}
\end{ruledtabular}

\end{table}

The studied ground states turn out to be seniority-zero states, 
and this means significant restrictions on Slater determinants present in the wave functions.
For example, as Table \ref{tabnu0} shows, considering the members of a given mode quartet,
if in a Slater determinant 
both modes with  $j_z=\vert j_z \vert$ are occupied,  then 
the two modes with  $j_z=-\vert j_z \vert$ 
are also occupied.

For further study, we introduce quartet operators by the definition 
\beq
{\cal Q}_{n,l,j,j_z}\equiv{\cal P}^{\rm PN}_{n,l,j,j_z}{\cal P}^{\rm PN}_{n,l,j,-j_z}. 
\eeq
They possess the symmetry
\bea
{\cal Q}_{n,l,j,j_z}={\cal Q}_{n,l,j,-j_z}.
\eea

Using this operator, the previous statement for seniority-zero states can be incorporated into the equation
\bea
\langle {\cal Q}_{n,l,j,j_z}\rangle=\langle \hat n_{n,l,j,\vert j_z \vert,-\frac{1}{2}} \hat n_{n,l,j,\vert j_z \vert,\frac{1}{2}} \rangle.
\eea
By this relation, for the studied states we can gain insight into some four-mode correlations 
merely from the values of two-mode correlations.
This provides us with the opportunity to study some aspects of quartet correlations, based solely on two-mode correlations.

We introduce the notations
\bea
P^{\rm PP}_{n,l,j,j_z}&\equiv&\langle \hat n_{n,l,j,j_z,-\frac{1}{2}} \hat  n_{n,l,j,-j_z,-\frac{1}{2}} \rangle,  \\
P^{\rm NN}_{n,l,j,j_z}&\equiv&\langle\hat n_{n,l,j,j_z,\frac{1}{2}} \hat  n_{n,l,j,-j_z,\frac{1}{2}} \rangle,  \\
P^{\rm PN}_{n,l,j,j_z}&\equiv&\langle\hat n_{n,l,j,j_z,-\frac{1}{2}} \hat  n_{n,l,j,-j_z,\frac{1}{2}} \rangle, 
\eea
and 
\bea
P^{\rm PPNN}_{n,l,j,j_z}&\equiv&\langle {\cal Q}_{n,l,j,j_z}\rangle.
\eea
These expectation values can be interpreted as 
the probabilities of finding the members of the given elementary proton--proton mode pairs, 
neutron--neutron mode pairs, proton--neutron mode pairs and mode quartets to be occupied. 
In Table \ref{tabP} we give these values for the even-even self-conjugate nuclei of the $sd$ shell.

Since Table \ref{tabnu0} shows that Slater determinants of the $\nu=0$ states are products of elementary pair operators
acting on the vacuum, and every orbital can form an elementary pair with only two orbitals,
we get the
\beq
n_{n,l,j,j_z,t_z}=P^{\rm PN}_{n,l,j,j_z}+{P}^{\rm PP}_{n,l,j,j_z}-P^{\rm PPNN}_{n,l,j,j_z} 
\eeq
relation for protons and the
\beq
n_{n,l,j,j_z,t_z}=P^{\rm PN}_{n,l,j,j_z}+{P}^{\rm NN}_{n,l,j,j_z}-P^{\rm PPNN}_{n,l,j,j_z} 
\eeq
relation for neutrons.

\begin{table*}[t]
\centering
\caption{\label{tabP}The values of $P^{\rm PP}$, $P^{\rm NN}$
and $P^{\rm PPNN}$ for the
$s_{1/2}$, $d_{3/2}$ and $d_{5/2}$ orbitals
in selected $sd$-shell nuclei.
In the studied cases, $P^{\rm PP}$ and $P^{\rm NN}$ have the same value denoted by $P^{\tau\tau}$.
The $n$, $l$, $j$ and $j_z$ indices are omitted, since $n$, $l$ and $j$ are determined by the subshell 
and the expectation values are independent of $j_z$.}

\renewcommand{\arraystretch}{1.}
\setlength{\tabcolsep}{4pt}

\begin{tabular}{lcccccccc}
\toprule
& \multicolumn{6}{c}{nondegenerate}
& \multicolumn{2}{c}{degenerate} \\
\cmidrule(lr){2-7}
\cmidrule(lr){8-9}

& \multicolumn{2}{c}{$s_{1/2}$}
& \multicolumn{2}{c}{$d_{3/2}$}
& \multicolumn{2}{c}{$d_{5/2}$}
& \multicolumn{2}{c}{} \\
\cmidrule(lr){2-3}
\cmidrule(lr){4-5}
\cmidrule(lr){6-7}
\cmidrule(lr){8-9}

Nucleus
&$P^{\rm PPNN}$ & $P^{\tau\tau}$
&$P^{\rm PPNN}$ & $P^{\tau\tau}$
&$P^{\rm PPNN}$ & $P^{\tau\tau}$
&$P^{\rm PPNN}$ & $P^{\tau\tau}$ \\
\midrule
$^{20}$Ne & 0.026 & 0.098 & 0.001 & 0.013 & 0.100 & 0.217 & 0.039 & 0.124 \\
$^{24}$Mg&0.109&0.237&0.002&0.025&0.320&0.468&0.128&0.265\\
$^{28}$Si&0.313&0.459&0.003&0.036&0.634&0.736&0.269&0.423\\
$^{32}$S&0.925&0.950&0.004&0.044&0.942&0.961&0.462&0.598\\
$^{36}$Ar&0.959&0.972&0.330&0.467&0.967&0.978&0.705&0.791\\
\bottomrule
\end{tabular}
\end{table*}

For commuting operators, the quantum mechanical covariance coincides with the classical statistical covariance \cite{Holevo2011}.
It measures the correlation between the two observables. 
The operators $\hat n_{n,l,j,j_z,-\frac{1}{2}} \hat  n_{n,l,j,-j_z,-\frac{1}{2}}$ 
and $\hat n_{n,l,j,j_z,\frac{1}{2}} \hat  n_{n,l,j,-j_z,\frac{1}{2}}$ commute, so we get the formula
\bea{\label{corr2}}
\frac{P^{\rm PPNN}_{n,l,j,j_z}-P^{\rm PP}_{n,l,j,j_z} P^{\rm NN}_{n,l,j,j_z}}
{\sqrt{P^{\rm PP}_{n,l,j,j_z}(1-P^{\rm PP}_{n,l,j,j_z})}\sqrt{P^{\rm NN}_{n,l,j,j_z}(1-P^{\rm NN}_{n,l,j,j_z})}}
\eea
for their correlation coefficient,
where the  identity
\bea
\hat n_{n,l,j,j_z,t_z}=\hat n_{n,l,j,j_z,t_z}^2
\eea
is applied.

The numerical values of these coefficients are presented in Table \ref{tabcorr} for even-even nuclei of the $sd$ shell. 
Our calculations showed that the correlation coefficients are independent of the $\vert j_z \vert$ values of the mode quartets,
so in Table \ref{tabcorr} we give only the $l$ and $j$ quantum numbers.

\begin{table}[t]
\centering
\caption{\label{tabcorr} Correlation coefficients for the
$s_{1/2}$, $d_{3/2}$ and $d_{5/2}$ orbitals
in selected $sd$-shell nuclei.}

\renewcommand{\arraystretch}{1.}
\setlength{\tabcolsep}{4pt}

\begin{tabular}{lcccc}
\toprule
& \multicolumn{3}{c}{nondegenerate}
& \multicolumn{1}{c}{degenerate} \\
\cmidrule(lr){2-4}
\cmidrule(lr){5-5}
Nucleus
& \multicolumn{1}{c}{$s_{1/2}$}
& \multicolumn{1}{c}{$d_{3/2}$}
& \multicolumn{1}{c}{$d_{5/2}$}
& \multicolumn{1}{c}{} \\
\midrule
$^{20}$Ne &0.187  &0.028  &0.306  &0.213   \\
$^{24}$Mg&  0.292& 0.042 & 0.405 &0.298\\
$^{28}$Si& 0.410 & 0.051 & 0.472 &0.370\\
$^{32}$S& 0.490 & 0.050 & 0.492 &0.431\\
$^{36}$Ar& 0.498 &0.450  & 0.498 &0.484\\
\bottomrule
\end{tabular}
\end{table}

In most of the cases presented in Table \ref{tabcorr}, the correlation coefficients deviate substantially from zero,
so the occupancy of proton and neutron mode pairs cannot be considered to be independent.
This is an expected consequence of the fact that the studied isovector pairing treats like and unlike nucleon pairs identically, 
which also gives rise to correlations between proton and neutron modes. 
The positive sign of the correlation coefficients shows that the common occupancy of members of a mode quartet is preferred.

Considering the mode quartets with $d_{\frac{3}{2}}$ quantum numbers in the case of nondegenerate SPEs,
the low values for nuclei $^{20}$Ne--$^{32}$S and the outstanding value for $^{36}$Ar are particularly striking. 
This behavior becomes clear when recalling  Fig. \ref{occup}, which demonstrates the filling of subshells.
Up to $^{32}$S the occupancy of the $d_{\frac{3}{2}}$ subshells is very low, so the low probabilities of occupancies yield low 
values for the coefficients according to Eq.  (\ref{corr2}). However, for $^{36}$Ar the probability of occupancy rises abruptly, 
yielding high values for the correlation coefficients.

Finally, we should emphasize 
that even in the case of degenerate SPEs, when the ground states of even-even nuclei
 are referred to as quartet condensates in the usual terminology \cite{Sandulescu2012a},
the occupied modes of the Slater determinants do not necessarily belong to the same mode quartet.
This means that the obtained relatively moderate values of correlation coefficients 
cannot be interpreted as moderate formation of quartets.
This also reveals that the angular momentum and isospin coupled expression of four-nucleon operators, 
which are usually referred to as $\alpha$-like quartets  \cite{Sandulescu2012a}, 
cannot be directly connected with the studied correlations.
However,  the observed four-mode correlations can be an aspect of the formation of $\alpha$-like quartets.

\section{\label{sec6}Summary}

In this paper, we study the isovector pairing interaction from the perspective of mode correlations.
Calculations are performed with uniform interaction strength
for ground states of self-conjugate $sd$-shell nuclei. Here we summarize the achieved results.

For these states, in the case of degenerate SPEs, analytical formulas are given for the one-mode entropies, 
and it is shown that one-mode entropies have the same value for all modes, 
which makes the total correlation equal to the one-body entanglement entropy and maximizes both.
In the presence of nondegenerate SPEs, one-mode entropies become mode dependent, 
but for the spherical ground states the coincidence of total correlation and one-body entanglement entropy remains,
because we considered only one major oscillator shell, where the $j$, $j_z$ and $t_z$ quantum numbers determine the
SP orbitals.

Considering the particle number dependence,  
we observed that the $s_\frac{1}{2}$ subshell closure can be well detected by total correlation and one-mode entropies. 
It is demonstrated that for the particle number dependence of one-mode entropies
a very rough estimate can be given based merely on the shell structure by a very simple 
trial function, which applies Slater determinants with equal coefficients.
This approximation predicts that one-mode entropies are maximal at the half-filling of the given subshell, 
and take zero values outside the given subshell.

Considering MIs, we demonstrate that for degenerate SPEs 
the ground states of self-conjugate nuclei show
a characteristic correlation pattern due to the large correlations between the members of the elementary mode pairs.
Furthermore, the relation of the values of MIs belonging to like and unlike elementary mode pairs reflects the 
odd-even staggering effect.

The correlation pattern observed for degenerate SPEs 
remains recognizable even in the case of nondegenerate SPEs, 
but obviously the values of MIs change.
Due to the unequal SPEs the independence of the MIs from the subshells of the modes ceases,
and the effect of shell structure becomes visible.
Moving away from the self-conjugate cases, enhancement of correlations in like mode pairs 
and washout of correlations in unlike mode pairs can be observed. 

For seniority-zero cases, using two-mode correlations we formulated a relation for the mode occupation numbers, 
using the fact that some four-mode correlations and two-mode correlations coincide.

\begin{acknowledgments}
We are grateful for the possibility to use the GenAI4Science service of the HUN-REN Cloud 
(see Héder et al. 2022; https://science-cloud.hu/), which helped us to improve language and check for typos.
\end{acknowledgments}

\bibliography{cikk2026bibtexv7}

\end{document}